# HardMonotonicRiskNet: A Cross-Horizon Monotonically Constrained Expert System for Credit Risk Assessment

Shuguang Xing[*]

School of Mathematics, Renmin University of China, Beijing 100872, China

[*] Corresponding author.

E-mail address: mingxixing66@gmail.com (S. Xing)

ORCID: https://orcid.org/0009-0009-9775-0070

**Abstract**

Nested-horizon credit risk assessment requires cumulative default probabilities to obey temporal containment: the predicted risk over a longer horizon must never fall below that over an embedded shorter horizon. Independent gradient-boosted trees and unconstrained multi-task neural networks frequently violate this logical constraint, while naive monotonic output layers applied to entangled representations struggle to separate transient short-term triggers from persistent credit deterioration. We propose HardMonotonicRiskNet, a monotonically constrained expert system that unifies structural compliance with horizon-specific representation learning. To process high-dimensional tabular inputs without parameter bloat, Direct Piecewise Linear Encoding (Direct PLE) preserves scalar feature structure and reduces first-layer parameter overhead relative to vectorized PLE. A tri-branch network regularized by Linear Centered Kernel Alignment (CKA) then disentangles shared baseline risk from short and long-horizon factors, feeding a Softplus-parameterized incremental head that enforces strict cross-horizon monotonicity by construction without post-hoc truncation and corresponds to a dynamic non-proportional odds model. Across strict out-of-time evaluations with multiple random seeds on Lending Club and a high-dimensional proprietary commercial credit dataset, HardMonotonicRiskNet outperforms deep multi-task baselines in discrimination, achieves the best results across all metrics on the proprietary dataset with statistically significant gains over tuned independent LightGBM across the long-term horizon, and surpasses LightGBM on the short-term Lending Club horizon, with zero monotonicity violations and low single-request CPU latency. Code repository: https://github.com/sgxing/HardMonotonicRiskNet.

## 1. Introduction

In modern commercial banks, consumer finance companies, and financial technology institutions, automated machine learning-based expert decision systems serve as the operational backbone for intelligent credit underwriting, dynamic risk-based pricing, credit-line lifecycle management, and regulatory capital provisioning under the Basel Accords. Throughout the personal consumer credit lifecycle, borrower default risk exhibits pronounced cross-horizon evolution. Modern financial risk control engines typically monitor and predict two complementary forward-looking horizons simultaneously:

(1) **Short-term default observation window (Month-on-Book 3, MOB3)**: Captures severe delinquency (e.g., 30+ days past due, DPD30+) within the first three repayment cycles after loan origination. Elevated MOB3 risk typically reflects first-payment default (FPD), acute liquidity shocks, deliberate application fraud, or organized fraud-ring infiltration.

(2) **Long-term cumulative default observation window (Month-on-Book 6, MOB6)**: Evaluates cumulative default status over the first six repayment cycles. MOB6 risk more deeply reflects chronic leverage overload, structural cash-flow imbalances, macroeconomic cyclical stress, and fundamental deterioration in long-term repayment capacity.

As highlighted by Bahadori and Hassanzadeh [1] in their systematic review of AI-based credit assessment in digital lending, modern financial risk expert systems must simultaneously balance high discriminative accuracy, algorithmic explainability, and cross-temporal consistency in non-stationary credit environments. For decades, tree-based gradient boosting decision trees (GBDT) [2]—such as LightGBM [3], XGBoost [4], and CatBoost [5]—have dominated credit card fraud detection and credit risk scoring owing to their noise robustness and feature-splitting capability [6]. However, when confronted with joint multi-horizon evaluation and inter-horizon logical monotonicity constraints, conventional tree ensembles lack native structural guarantees of cross-horizon monotonicity. Despite the tight temporal containment relationship between short-term and long-term cumulative default, prevailing industry practice still relies heavily on an "independent single-task modeling pipeline," training two disconnected GBDT models separately for MOB3 and MOB6. This fragmented paradigm exposes two fundamental dilemmas in production deployment:

(1) **Dilemma I (Tabular representation gap)**: Credit risk datasets consist of high-dimensional continuous variables—such as debt-to-income ratios, credit utilization rates, and multi-platform credit inquiry frequencies—characterized by heavy-tailed distributions, multimodal clusters, and sharp local step thresholds. GBDTs naturally capture such local step functions via recursive orthogonal splits. In contrast, standard multilayer perceptrons (MLPs) suffer from smooth, low-frequency spectral bias and struggle to fit sharply fluctuating decision boundaries without appropriate inductive priors, causing deep learning to generally lag behind tree models on irregular, heavy-tailed tabular data [7,8].

(2) **Dilemma II (Cumulative risk monotonic inversion)**: By temporal subset inclusion and probability measure definition, defaulting within the first three months is a strict subset of cumulative default within the first six months (i.e., $y_{\text{st}} = 1$ necessarily implies $y_{\text{lt}} = 1$). Under a coherent conditional probability measure, $P(\text{MOB6}) \geq P(\text{MOB3})$ must hold universally. However, because independent models learn separately, boundary test samples frequently exhibit anomalous probability inversions ($P(\text{MOB6}) < P(\text{MOB3})$). Such logical contradictions undermine the explainability and credibility of automated decision systems, distort risk-based pricing and credit-line allocation, and trigger regulatory compliance scrutiny.

Although standard multi-task learning (MTL) paradigms—such as Shared-Bottom [9] and Multi-gate Mixture-of-Experts (MMoE) [10]—share latent representations across tasks, their unconstrained top-level prediction heads still cannot prevent cross-horizon inversions. Soft-constraint approaches, such as hinge-loss penalties, are highly sensitive to Lagrangian multiplier tuning, prone to saddle-point oscillations [11], and susceptible to gradient conflicts and negative transfer during joint updates [12]. More critically, soft penalties only suppress violations at discrete empirical training points and cannot provide a strict 0% violation mathematical guarantee on unseen out-of-sample data [13,14].

Rather than treating multi-horizon default prediction as an unconstrained black-box curve-fitting problem, we formalize domain-specific financial knowledge—namely, cumulative event containment and decoupled temporal risk mechanisms—directly into the network topology as hard structural inductive biases. To resolve both dilemmas simultaneously, we propose HardMonotonicRiskNet, a hard-monotonically constrained multi-task tabular deep learning expert system tailored for multi-horizon credit risk assessment. The main contributions of this study are summarized as follows:

(1) **Real-domain Direct Piecewise Linear Encoding (Direct PLE)**: Extending numerical feature binning [15] to $(-\infty, +\infty)$ while preserving scalar dimensionality, we construct an additive piecewise linear encoder with closed-form bin-width initialization. We prove this yields an exact global identity mapping at step 0, eliminating cold-start collapse and tail-order information loss while enabling tree-like local step fitting.

(2) **Tri-branch orthogonal representation disentanglement backbone**: We explicitly decouple the latent space into a shared creditworthiness representation $z_s$, a short-term acute liquidity shock representation $z_{\mathrm{st}}$, and a long-term structural solvency representation $z_{\mathrm{lt}}$, regularized by a Linear CKA-based orthogonality penalty ($\mathcal{L}_{\mathrm{orth}}$) [16] to suppress negative task transfer.

(3) **Hard monotonic incremental prediction head**: By parameterizing the long-term default logit additively over the short-term logit via a strictly positive softplus increment, our output topology mathematically guarantees $P(\mathrm{MOB6}) \geq P(\mathrm{MOB3})$ across the entire input space with an unconditional $0.00\%$ violation rate ($\mathrm{VR} = 0.00\%$).

The remainder of this paper is organized as follows. Section 2 reviews related work on credit risk expert systems, tabular deep learning, multi-task learning, monotonic neural networks, and survival analysis. Section 3 formalizes the multi-horizon default prediction problem. Section 4 details the HardMonotonicRiskNet architecture and theoretical proofs. Section 5 presents empirical evaluations, ablation studies, and sensitivity analyses. Section 6 discusses deployment, regulatory compliance, and expert system integration. Section 7 concludes the paper with limitations and future research directions.

## 2. Related work

### *2.1. Evolution of credit risk assessment expert systems*

Credit scoring has evolved substantially from traditional linear scorecards to complex machine learning and deep learning architectures [17]. Gradient boosting decision trees have long served as the de facto standard in commercial bank underwriting pipelines due to their efficient capture of step-wise nonlinearities in continuous features, native missing-value handling, and fast inference. However, as retail banking transitions from static origination approval to full-lifecycle portfolio management, maintaining dozens of isolated GBDT scorecards incurs heavy maintenance overhead, cross-horizon latency bottlenecks, and irreconcilable logical inconsistencies.

Furthermore, stringent regulatory frameworks—such as the Basel Accords, the U.S. Fair Credit Reporting Act (FCRA), and EU GDPR Article 22—mandate both cross-temporal probability coherence for capital provisioning and transparent adverse-action attribution, rendering disconnected black-box ensembles increasingly untenable in production expert systems.

### *2.2. Tabular deep learning and numerical feature encoding*

Enabling deep neural networks to match or surpass decision trees on tabular data remains a central research focus. TabNet [18] mimics sparse tree-based feature selection, while FT-Transformer [19] leverages self-attention to capture high-order cross-feature interactions. Recently, Transformer-based tabular models have also been explored in credit scoring; for example, Vieira et al. [20] proposed a fairness-aware TabTransformer framework to represent high-cardinality categorical features and mitigate regional bias. Nevertheless, TabNet incurs sequential multi-step dependencies and FT-Transformer suffers from quadratic $\mathcal{O}(D^2)$ complexity with respect to feature count, both hindering low-latency online banking inference. As demonstrated in large-scale credit scoring benchmarks by Gunnarsson et al. [21], standard neural networks lacking tabular inductive biases generally underperform XGBoost on static tabular features, prompting the "Do or Don't" debate for deep learning in credit risk.

Furthermore, because tabular features exhibit heterogeneous physical scales and lack spatial smoothness, standard neural networks are constrained by spectral bias [22,23] and struggle to capture sharp local threshold jumps [24]. Gorishniy et al. [15] systematically evaluated Periodic Embeddings and Piecewise Linear Encoding (PLE), showing that complex cross-feature attention is not essential—equipping a compact MLP with PLE enables it to rival GBDTs. Their subsequent TabM architecture [25] integrates BatchEnsemble parameter-sharing adapters into a lightweight MLP backbone to simulate an implicit ensemble with low overhead. Similarly, Holzmüller et al. [26] demonstrated with RealMLP that well-regularized MLP architectures with proper numerical preprocessing achieve a favorable accuracy–runtime tradeoff competitive with boosted trees on medium-to-large tabular benchmarks. However, expanding hundreds of credit risk features into high-dimensional vectors linearly inflates parameter counts. To meet high-concurrency credit gateway demands, we propose a scalar-preserving Direct PLE scheme with closed-form geometric initialization to ensure optimization stability.

### *2.3. Multi-task learning and representation disentanglement in financial decision-making*

Multi-task learning (MTL) improves generalization across related tasks via shared latent representations [9], spanning hard parameter sharing (e.g., Shared-Bottom [9]) and gated expert sharing (e.g., MMoE [10]). While MTL excels in recommender systems, short-term acute default and long-term cumulative delinquency exhibit distinct feature sensitivities, making naive parameter sharing prone to negative transfer. Although advanced gating architectures such as MMoE [10] and Progressive Layered Extraction (PLE-MTL) [27] dynamically allocate hidden representations via soft attention gates to mitigate negative transfer, they still rely on independent top-level output heads (e.g., separate Sigmoid mappings). Consequently, they cannot enforce strict order constraints between cross-horizon probabilities on boundary samples ($P(\text{MOB6}) < P(\text{MOB3})$). Eliminating this cross-horizon probability inversion requires combining explicit subspace disentanglement—such as Domain Separation Network-style orthogonalization [28] regularized via Linear CKA [16]—with a structural hard-monotonicity guarantee at the output topology level.

## *2.4. Monotonic neural networks and constrained machine learning*

Monotonicity constraints are vital for compliance, trustworthiness, and domain consistency in high-stakes credit systems [13,29]. Early monotonic networks imposed non-negative weight constraints across all hidden layers [30,31], which severely degraded representational capacity [32]. Constrained Monotonic Neural Networks (CMNN) [33,34] achieved non-negative partial derivatives via weight reparameterization and monotonic activations, while Deep Lattice Networks (DLN) [35] stacked calibrators and micro-lattices with projected gradient descent to model partial monotonicity. However, both CMNN and DLN focus on static input-to-output monotonicity ($X \rightarrow Y$) rather than inter-horizon output-to-output logical monotonicity ($Y_{\text{st}} \subseteq Y_{\text{lt}}$), and DLN faces optimization and latency bottlenecks on hundreds of continuous features. Other studies have explored Lagrangian counterexample penalties [36] or post-hoc isotonic calibration [37,38]. Recently, Haas [39] integrated rule-based knowledge and prescriptive machine learning to penalize compliance violations with post-hoc calibration. However, soft-constrained schemes cannot mathematically guarantee $0\%$ out-of-sample violations on unseen inputs, while post-hoc monotonic truncation introduces non-differentiable step discontinuities that distort probability calibration and invalidate gradient-based feature attribution. In contrast, HardMonotonicRiskNet decouples feature representation from monotonicity enforcement: Direct PLE preserves full nonlinear capacity in the lower layers, while the differentiable softplus incremental head enforces strict cross-horizon order at the output with $\mathcal{O}(1)$ unconstrained gradient updates (VR = 0.00%).

## *2.5. Survival analysis and discrete-time dynamic default modeling*

Credit default can also be framed as a right-censored time-to-first-event problem in survival analysis [40]. Classical discrete-time hazard modeling originated with Efron's Logistic Hazard model [41] and was scaled to deep learning by Gensheimer and Narasimhan [42] via Nnet-survival, which outputs discrete hazard rates $h_k$ at each time step and derives cumulative default probability as:

$$P(T \leq t) = 1 - \prod_{k=1}^{t}(1 - h_k)$$

While this product formulation naturally ensures monotonicity over $t$, it faces three practical limitations in regulatory credit scoring:

(1) Multiplicative chaining amplifies early hazard estimation errors and causes gradient attenuation across horizons;

(2) Survival models require dense multi-step discrete labels, whereas financial institutions focus on specific regulatory horizons (MOB3 and MOB6), making intermediate discretization noisy;

(3) Existing survival networks feed all features into a shared backbone without orthogonally disentangling acute liquidity shocks from chronic solvency deterioration.

HardMonotonicRiskNet directly targets key regulatory horizons with explicit representation disentanglement and an additive softplus head, preserving both strict order and strong discriminative power.

## 3. Problem formulation and theoretical foundations

Let $D = \left(x_i, y_{i,\text{st}}, y_{i,\text{lt}}\right)_{i=1}^{N}$ denote a historical consumer credit dataset, where $x_i \in \mathbb{R}^D$ is the D-dimensional continuous risk feature vector of borrower i at loan origination, and $y_{i,\text{st}}$, $y_{i,\text{lt}} \in 0,1$ denote binary default indicators for the short-term (MOB3) and long-term cumulative (MOB6) observation windows, respectively (1 for default, 0 for non-default).

**Definition 1 (Cross-horizon temporal containment)**: Because the MOB3 observation window is a strict temporal subset of the MOB6 cumulative window, default events satisfy a deterministic one-way implication:

$$y_{i,\text{st}} = 1 \Rightarrow y_{i,\text{lt}} = 1, \forall i \in 1,2,\ldots,N \tag{1}$$

**Definition 2 (Monotonic consistency condition):** Let $p_{\text{st}}(x) = P(y_{\text{st}} = 1 \mid x)$ and $p_{\text{lt}}(x) = P(y_{\text{lt}} = 1 \mid x)$ denote the predicted short-term and long-term default probabilities for feature vector $x$. A financially coherent expert system must satisfy global monotonic consistency:

$$p_{\text{lt}}(x) \geq p_{\text{st}}(x), \forall x \in \mathcal{X} \tag{2}$$

**Definition 3 (Violation Rate, VR):** On a cross-horizon evaluation set of $M$ samples, the empirical violation rate is defined as the percentage of samples breaking monotonic consistency:

$$\text{VR} = \frac{1}{M}\sum_{i=1}^{M} \mathbb{I}(p_{\text{st}}(x_i) > p_{\text{lt}}(x_i)) \times 100\% \tag{3}$$

Rather than treating Definitions 1–3 merely as post-hoc evaluation criteria, we formalize Eq. (2) as an invariant domain-knowledge constraint that directly governs the architectural topology of HardMonotonicRiskNet in Section 4.

# 4. HardMonotonicRiskNet expert system architecture

## *4.1. Overall architecture overview*

To simultaneously address tabular local threshold fitting, multi-task negative transfer, and cross-horizon probability inversion, we propose HardMonotonicRiskNet. As illustrated in Fig. 1, the architecture comprises four bottom-up stages: (1) quantile discretization and Direct PLE; (2) tri-branch orthogonal representation disentanglement backbone; (3) cumulative hard-monotonic risk calibration head; and (4) joint multi-task supervised and decorrelation optimization.

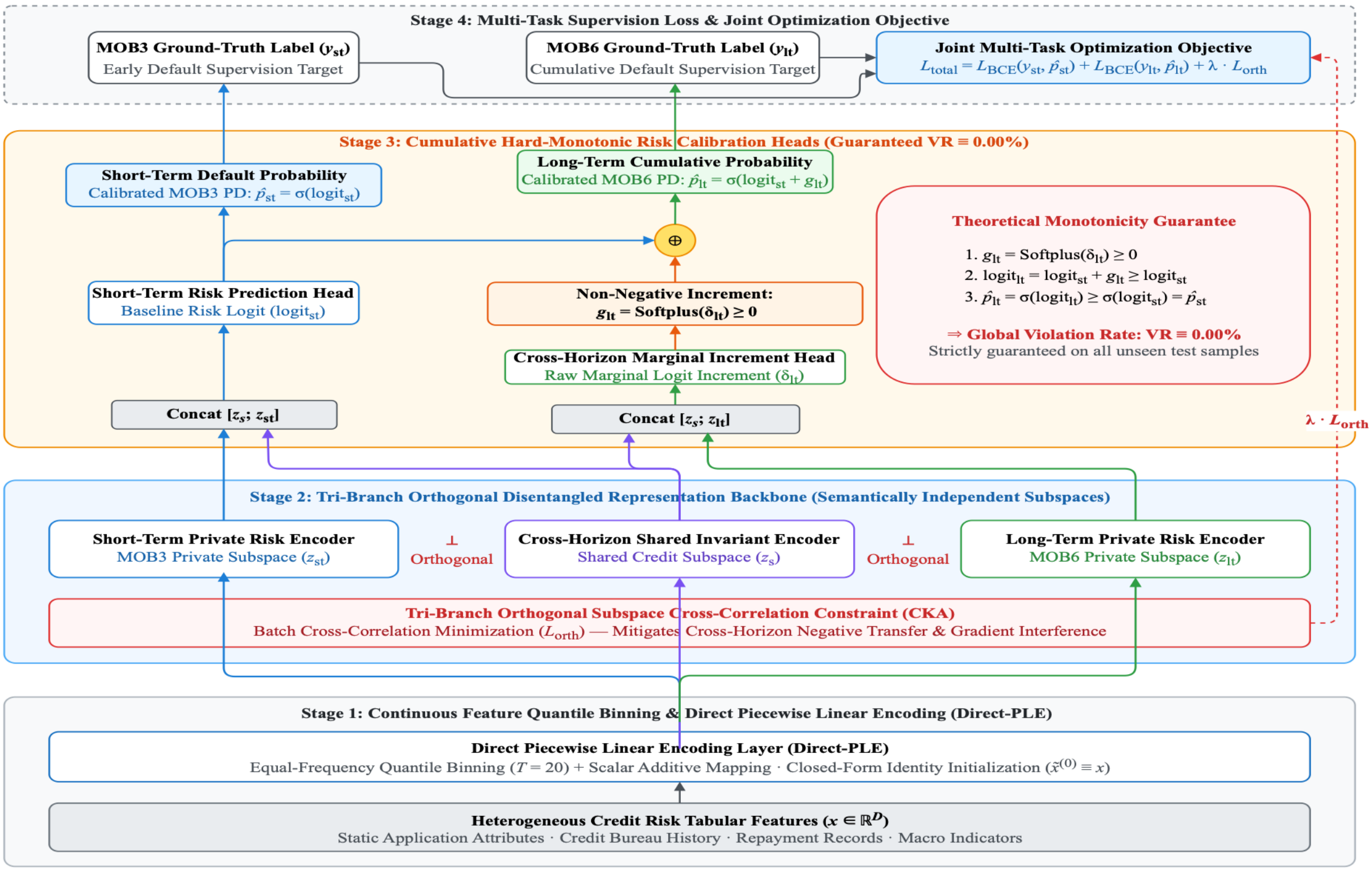

Fig. 1. Overall conceptual architecture topology of HardMonotonicRiskNet.

### *4.2. Stage 1: Direct Piecewise Linear Encoding (Direct PLE)*

Credit risk features $x = (x_1, x_2, \dots, x_D)^T \in \mathbb{R}^D$ exhibit heavy skewness, extreme out-of-time (OOT) tail values, and sharp default thresholds. Unlike standard PLE [15]—which maps each scalar feature into a high-dimensional vector bounded strictly within $[0,1]$ and truncates values outside the empirical training range—we propose **Direct PLE**, which continuously extends piecewise linear encoding to the entire real domain $\mathbb{R}$ while preserving scalar dimensionality. Specifically, we partition the training distribution of each feature $x_j$ ($j \in \{1, \dots, D\}$) into $T$ quantile bins defined by $T + 1$ ordered boundaries:

$$b_{j,0} < b_{j,1} < \cdots < b_{j,T} \tag{4}$$

For any unbounded scalar input $x_j \in \mathbb{R}$, its activation $e_k(x_j)$ in the $k$-th bin ($k \in \{1, \dots, T\}$) is formulated with semi-unbounded terminal bins:

$$e_k(x_j) = \begin{cases} \min\left(1.0, \dfrac{x_j - b_{j,0}}{b_{j,1} - b_{j,0}}\right), & k = 1 \\ \text{clip}\left(\dfrac{x_j - b_{j,k-1}}{b_{j,k} - b_{j,k-1}}, 0.0, 1.0\right), & k = 2, \dots, T - 1 \\ \max\left(0.0, \dfrac{x_j - b_{j,T-1}}{b_{j,T} - b_{j,T-1}}\right), & k = T \end{cases} \tag{5}$$

**Theoretical necessity of real-domain extension**: In retail credit scoring, chronological OOT test cohorts frequently contain extreme tail observations ($x_j < b_{j,0}$ or $x_j > b_{j,T}$) on metrics such as credit inquiry counts or debt-to-income ratios, as well as out-of-domain sentinel values (e.g., $-1$ for missingness). Standard hard $[0,1]$ clipping across all bins collapses all tail borrowers onto constant boundary saturated states ($0$ or $1$), inducing both zero-gradient saturation and tail-order information loss. By leaving the lower tail of $k = 1$ and the upper tail of $k = T$ unbounded, Eq. (5) continuously extrapolates Direct PLE over $(-\infty, +\infty)$, preserving strict tail-order discriminability, non-vanishing gradients for extreme-risk borrowers, and exact global identity-mapping feasibility across all of $\mathbb{R}$.

To prevent linear parameter explosion in high-dimensional financial tables, we aggregate the bin activations via a scalar-preserving additive projection:

$$\tilde{x}_j = \sum_{k=1}^{T} w_{j,k} e_k(x_j) + b_j \tag{6}$$

where $w_j = [w_{j,1}, \ldots, w_{j,T}] \in \mathbb{R}^T$ denotes learnable bin-wise slopes and $b_j \in \mathbb{R}$ is a feature-level bias. The calibrated vector $\tilde{x} = [\tilde{x}_1, \ldots, \tilde{x}_D] \in \mathbb{R}^D$ is fed directly into the downstream disentanglement backbone.

Parameter complexity advantage: Standard tensor-based PLE expands each feature into a $T$-dimensional vector, requiring $\mathcal{O}(3 \cdot D \cdot T \cdot h_1)$ first-layer parameters across three parallel encoders of width $h_1$. In contrast, Direct PLE decouples 1D piecewise-linear calibration from cross-feature interaction, reducing total encoding and first-layer parameters to $\mathcal{O}(D(T + 1) + 3 \cdot D \cdot h_1)$. On our proprietary dataset ($D = 215, T = 20, h_1 = 128$), tensor-based PLE requires $3 \times 215 \times 20 \times 128 = 1{,}651{,}200$ first-layer parameters, whereas Direct PLE requires only $215 \times 21 + 3 \times 215 \times 128 = 87{,}075$ parameters—a 94.73% reduction that mitigates tail overfitting while acting as a low-rank bottleneck.

Closed-form bin-width identity initialization: Naive zero initialization ($w_j = 0, b_j = 0$) collapses $\tilde{x} \equiv 0$, whereas random Gaussian initialization disrupts feature ordering and induces cold-start instability. We initialize parameters using physical bin widths:

$$w_{j,k}^{(0)} = b_{j,k} - b_{j,k-1} = \text{width}_{j,k} \tag{7}$$

$$b_j^{(0)} = b_{j,0} \tag{8}$$

**Proposition 1 (Global Step-0 Identity Mapping on $\mathbb{R}$):** Under the initialization $w_{j,k}^{(0)} = b_{j,k} - b_{j,k-1}$ and $b_j^{(0)} = b_{j,0}$, Direct PLE reduces to an exact identity mapping $\tilde{x}_j^{(0)} \equiv x_j$ for all $x_j \in (-\infty, +\infty)$.

(1) When $b_{j,0} \leq x_j \leq b_{j,T}$ and $x_j$ falls in bin m ($b_{j,m-1} \leq x_j < b_{j,m}$), bins $1..m-1$ are saturated ($e_k = 1$), bin $m$ has partial activation $e_m = (x_j - b_{j,m-1})/\text{width}_{j,m}$, and bins $m+1..T$ are inactive ($e_k = 0$). Substituting Eqs. (7)–(8) into Eq. (6) yields: $\tilde{x}_j^{(0)} = b_{j,0} + \sum_{k=1}^{m-1}(b_{j,k} - b_{j,k-1}) \cdot 1 + (b_{j,m} - b_{j,m-1}) \cdot \left[\frac{(x_j - b_{j,m-1})}{b_{j,m} - b_{j,m-1}}\right] + 0 \equiv x_j$.

(2) When $x_j < b_{j,0}$, only bin 1 is active (without lower clipping), yielding $\tilde{x}_j^{(0)} = b_{j,0} + (b_{j,1} - b_{j,0}) \cdot \frac{x_j - b_{j,0}}{b_{j,1} - b_{j,0}} + 0 \equiv x_j$.

(3) When $x_j > b_{j,T}$, bins $1..T-1$ are saturated and bin $T$ is unbounded above, yielding $\tilde{x}_j^{(0)} = b_{j,0} + \sum_{k=1}^{T-1}(b_{j,k} - b_{j,k-1}) \cdot 1 + (b_{j,T} - b_{j,T-1}) \cdot \frac{x_j - b_{j,T-1}}{(b_{j,T} - b_{j,T-1})} = b_{j,T-1} + (x_j -$

$b_{j,T-1}) \equiv x_j$.

Thus, at step 0, Direct PLE is strictly equivalent to an identity mapping $\tilde{x}^{(0)} \equiv x$, allowing smooth linear initialization before adapting $w$ to local risk step-changes during backpropagation.

### *4.3. Stage 2: Tri-branch orthogonal representation disentanglement backbone*

The calibrated vector $\tilde{x}$ is projected in parallel through three isomorphic two-layer MLP encoders:

$$z_s = E_s(\tilde{x}) \in \mathbb{R}^{d_s} \tag{9}$$

$$z_{\mathrm{st}} = E_{\mathrm{st}}(\tilde{x}) \in \mathbb{R}^{d_{\mathrm{st}}} \tag{10}$$

$$z_{\mathrm{lt}} = E_{\mathrm{lt}}(\tilde{x}) \in \mathbb{R}^{d_{\mathrm{lt}}} \tag{11}$$

where $z_s$ captures inherent cross-horizon creditworthiness, $z_{\mathrm{st}}$ captures acute short-term liquidity shocks, and $z_{\mathrm{lt}}$ captures structural long-term solvency deterioration. Each encoder maps D-dimensional inputs through a 128-unit hidden layer (ReLU, Dropout $p = 0.5$) to a 64-dimensional bottleneck representation.

To promote subspace disentanglement and prevent the private encoders from collapsing into the shared space, we adopt a Domain Separation Network-style [28] orthogonality penalty formulated via Linear Centered Kernel Alignment (CKA) [16]:

$$\mathcal{L}_{\mathrm{orth}} = \frac{1}{3}\left(\mathrm{CKA}(z_s, z_{\mathrm{st}}) + \mathrm{CKA}(z_s, z_{\mathrm{lt}}) + \mathrm{CKA}(z_{\mathrm{st}}, z_{\mathrm{lt}})\right) \tag{12}$$

For batch latent matrices $\boldsymbol{U} \in \mathbb{R}^{B \times d_u}$ and $\boldsymbol{V} \in \mathbb{R}^{B \times d_v}$, we standardize along the batch dimension (batch size B):

$$\widetilde{\boldsymbol{U}} = \boldsymbol{H}\boldsymbol{U} = \boldsymbol{U} - \frac{1}{B}\mathbf{1}\mathbf{1}^{\mathrm{T}}\boldsymbol{U}$$

$$\widetilde{\boldsymbol{V}} = \boldsymbol{H}\boldsymbol{V} = \boldsymbol{V} - \frac{1}{B}\mathbf{1}\mathbf{1}^{\mathrm{T}}\boldsymbol{V}$$

$$\mathrm{CKA}(\boldsymbol{U}, \boldsymbol{V}) = \frac{\left\|\widetilde{\boldsymbol{U}}^{\mathrm{T}}\widetilde{\boldsymbol{V}}\right\|_F^2}{\sqrt{\left\|\widetilde{\boldsymbol{U}}^{\mathrm{T}}\widetilde{\boldsymbol{U}}\right\|_F^2 + \epsilon} \cdot \sqrt{\left\|\widetilde{\boldsymbol{V}}^{\mathrm{T}}\widetilde{\boldsymbol{V}}\right\|_F^2 + \epsilon}} \in [0,1]$$

where $\boldsymbol{H} = \boldsymbol{I}_B - \frac{1}{B}\mathbf{1}\mathbf{1}^{\mathrm{T}}$ denotes the centering matrix,$\mathbf{1} \in \mathbb{R}^{B \times 1}$ is a column vector of ones, $\boldsymbol{I}_B$ is the $B \times B$ identity matrix, and $\epsilon = 10^{-8}$ is a numerical stability constant. Minimizing $\mathcal{L}_{\text{orth}}$ promotes pairwise linear decorrelation across the latent subspaces ($z_{\text{st}} \perp z_s \perp z_{\text{lt}}$), mitigating cross-task gradient interference; while second-order cross-correlation regularization does not guarantee strict nonlinear statistical independence, it serves as a lightweight and effective inductive bias at the bottleneck layer.

### *4.4. Stage 3: Cumulative hard-monotonic risk calibration head*

The short-term prediction head $H_{\text{st}}$ (MLP: 128→64→1, ReLU, Dropout $p = 0.5$) produces an unconstrained short-term logit:

$$\text{logit}_{\text{st}} = H_{\text{st}}([z_s, z_{\text{st}}]) \tag{13}$$

Crucially, the long-term logit is parameterized additively via an isomorphic incremental network $H_{\Delta}$:

$$\delta_{\text{lt}} = H_{\Delta}([z_s, z_{\text{lt}}]) \tag{14}$$

$$\text{logit}_{\text{lt}} = \text{logit}_{\text{st}} + \text{softplus}(\delta_{\text{lt}}) \tag{15}$$

where $\text{softplus}(u) = \ln\left(1 + \exp(u)\right) > 0$ holds everywhere on $\mathbb{R}$. Final probabilities are obtained via the strictly monotonic Sigmoid function $\sigma(\cdot)$:

$$p_{\text{st}} = \sigma(\text{logit}_{\text{st}}), p_{\text{lt}} = \sigma(\text{logit}_{\text{lt}}) \tag{16}$$

**Theorem 1 (Global Cross-Horizon Hard-Monotonicity and Asymptotic Tightness)**: For any finite input $x \in \mathcal{X}$, the predicted default probabilities satisfy the strict ordering $p_{\text{lt}}(x) > p_{\text{st}}(x)$, guaranteeing an unconditional empirical violation rate $\text{VR} \equiv 0.00\%$ across arbitrary out-of-distribution inputs. Moreover, as $\delta_{\text{lt}}(x) \to -\infty$, $\text{softplus}\left(\delta_{\text{lt}}(x)\right) \to 0$, enabling $p_{\text{lt}}(x)$ to approximate the non-strict boundary $p_{\text{lt}}(x) = p_{\text{st}}(x)$ arbitrarily closely on compact sets (and realize exact equality under IEEE 754 single-precision underflow for $\delta_{\text{lt}}(x) < -16$).

Proof: For any real output $\delta_{\text{lt}} \in \mathbb{R}$, $\text{softplus}(\delta_{\text{lt}}) = \ln(1 + \exp(\delta_{\text{lt}})) > 0$, so $\text{logit}_{\text{lt}}(x) - \text{logit}_{\text{st}}(x) = \text{softplus}(\delta_{\text{lt}}) > 0$. Because $\sigma(u)$ has a strictly positive derivative $d\sigma(u)/du = \sigma(u)(1 - \sigma(u)) > 0$ , $\sigma(\cdot)$ is strictly monotonically increasing, yielding $p_{\text{lt}}(x) = \sigma(\text{logit}_{\text{lt}}(x)) > \sigma(\text{logit}_{\text{st}}(x)) = p_{\text{st}}(x)$. Hence $\mathbb{I}\left(p_{\text{lt}}(\boldsymbol{x}) < p_{\text{st}}(\boldsymbol{x})\right) = 0$ and $\text{VR} \equiv 0.00\%$.

**Corollary 1 (Multi-stage lifecycle extension):** For $K$ ordered cumulative horizons

$t_1, t_2, \ldots, t_K$ (e.g., MOB3 → MOB6 → MOB12 → MOB24), defining:

$$\text{logit}_{t_k}(\boldsymbol{x}) = \text{logit}_{t_1}(\boldsymbol{x}) + \sum_{m=2}^{k} \text{softplus}\left(\delta_{t_m}(\boldsymbol{x})\right) \tag{17}$$

guarantees strict chained monotonicity:

$$p_{t_1}(\boldsymbol{x}) < p_{t_2}(\boldsymbol{x}) < \cdots < p_{t_K}(\boldsymbol{x}), \forall \boldsymbol{x} \in \mathcal{X} \tag{18}$$

**Theorem 2 (Equivalence to a dynamic non-proportional odds model and implicit hazard rate):** The incremental topology in Eq. (15) is statistically equivalent to a dynamic non-proportional odds model [43], where:

(1) The cross-horizon odds ratio varies dynamically with borrower heterogeneity: $\text{OR}(\boldsymbol{x}) = \frac{\text{Odds}_{\text{lt}}(\boldsymbol{x})}{\text{Odds}_{\text{st}}(\boldsymbol{x})} = 1 + \exp\left(\delta_{\text{lt}}(\boldsymbol{x})\right) > 1$;

(2) The implicitly induced discrete conditional interval hazard $h_2(x) = \mathbb{P}(Y_{\text{lt}} = 1 \mid Y_{\text{st}} = 0, \boldsymbol{x})$ is strictly bounded in (0, 1) with the closed-form solution: $h_2(\boldsymbol{x}) = \frac{p_{\text{st}}(\boldsymbol{x}) \exp\left(\delta_{\text{lt}}(\boldsymbol{x})\right)}{1 + p_{\text{st}}(\boldsymbol{x}) \exp\left(\delta_{\text{lt}}(\boldsymbol{x})\right)}$.

Crucially, unlike classical proportional odds models that assume a constant odds ratio across all individuals, $\text{OR}(x) = 1 + \exp\left(\delta_{lt}(x)\right)$ adapts nonlinearly to borrower heterogeneity, allowing the expert system to capture varying risk-acceleration trajectories (e.g., prime-looking borrowers exhibiting latent long-term leverage deterioration). Simultaneously, through the residual identity gradient ($\frac{\partial \text{logit}_{\text{lt}}}{\partial \text{logit}_{\text{st}}} \equiv 1$), this additive topology eliminates the multiplicative gradient attenuation suffered by discrete-time survival networks such as Nnet-survival (see Appendix B for the complete mathematical proof).

### *4.5. Stage 4: Joint multi-task loss and regularization objective*

The entire expert system is trained end-to-end by minimizing:

$$\mathcal{L}_{\text{total}} = \mathcal{L}_{\text{BCE}}(y_{\text{st}}, p_{\text{st}}) + \mathcal{L}_{\text{BCE}}(y_{\text{lt}}, p_{\text{lt}}) + \lambda_{\text{orth}} \mathcal{L}_{\text{orth}} \tag{19}$$

where $\lambda_{\text{orth}}$ balances predictive discrimination and latent subspace orthogonality.

# 5. Empirical evaluation and results analysis

## *5.1. Experimental setup*

### *5.1.1. Datasets and out-of-time splitting protocol*

To evaluate cross-domain generalization, we conduct experiments on the public Lending Club benchmark [44] (917,900 loans) and a proprietary consumer credit dataset from a licensed domestic retail financial institution (299,998 loans, 215 continuous features covering borrower demographics, repayment aggregations, and multi-platform credit inquiries).

Lending Club extraction and label derivation: We select all unsecured personal loans originated between June 1, 2016 and June 1, 2018, ensuring every loan has a complete 6-month observation window. To prevent look-ahead data leakage, post-origination variables (e.g., principal repayments and collection fees) are strictly removed. Based on origination timestamps (issue_d) and monthly payment records, a loan is labeled $y_{\text{st}} = 1$ (MOB3 default) if it reaches 30+ days past due (DPD30+) within 3 months, and $y_{\text{lt}} = 1$ (MOB6 default) if it experiences DPD30+ or Charged Off status within 6 months, strictly satisfying $y_{\text{st}} = 1 \Longrightarrow y_{\text{lt}} = 1$.

Preprocessing protocol: Because credit continuous features are naturally non-negative ($[0, +\infty)$), missing values are uniformly assigned an out-of-domain sentinel of −1, which is naturally isolated into the leftmost boundary bin in both Direct PLE and tree histograms without value collision. Missing categorical values are grouped into a separate category and encoded via Weight of Evidence (WOE) computed strictly on the training set's MOB6 labels, then fed into Direct PLE alongside continuous features. Using training-only MOB6 labels for WOE encoding avoids high-variance estimation on sparse short-term defaults (e.g., Lending Club's 0.99% MOB3 positive rate), maintains a unified input feature space $x \in \mathbb{R}^D$ across all shared and task-specific branches, and prevents any out-of-time target leakage. Both datasets follow strict chronological out-of-time (OOT) splits, as summarized in Table 1.

**Table 1**

Summary statistics of datasets.

| Dataset | Total Samples | Features | MOB3 Positive Rate | MOB6 Positive Rate | Train Set | Validation Set | Test Set (OOT) |
| --- | --- | --- | --- | --- | --- | --- | --- |
| Lending Club | 917,900 | 102 | 0.99% | 2.60% | 642,530 | 137,685 | 137,685 |
| Proprietary Dataset | 299,998 | 215 | 8.07% | 12.25% | 199,063 | 54,715 | 46,220 |

### *5.1.2. Baseline models and hyperparameter specifications*

Baselines span two paradigms: (1) Tree baselines: LightGBM tuned via 100 rounds of random search (evaluated as raw independent pairs); (2) Deep learning baselines: independent single-task MLP pairs, Shared-Bottom BaseMTL, soft-constrained BaseMTL + SoftPenalty ($\lambda \cdot \max(0, p_{\text{st}} - p_{\text{lt}})$, $\lambda \in \{0.5,5\}$), Progressive Layered Extraction (PLE-MTL), multi-task TabM, and discrete-time Nnet-survival. All deep models use the AdamW optimizer [45].

Controlled-variable protocol and baseline fairness: Because tree ensembles and neural networks have distinct optimization landscapes, LightGBM undergoes 100 rounds of random search to establish a strongly tuned tree upper bound. Across all deep learning baselines and HardMonotonicRiskNet, we avoid model-specific hyperparameter hacking and adopt a unified, validation-verified training protocol (AdamW, learning rate $\eta = 5 \times 10^{-4}$, weight decay $\lambda_{wd} = 0.1$ (Lending Club) and $\lambda_{wd} = 0.5$ (Proprietary), batch size $B = 512$, early stopping patience = 20, aligned hidden widths 128 → 64, and default quantile bin resolution T = 20 for Direct PLE and TabM-MTL). Furthermore, BaseMTL and PLE-MTL follow their original formulations using standardized continuous features without our Direct PLE module, preventing attribution confounding with our core encoding contribution; the isolated effect of Direct PLE on MTL backbones is quantified in Table 5 (M1 vs. M3 and M2 vs. M5), while TabM represents the state-of-the-art baseline natively equipped with piecewise-linear embeddings.

Rationale for baseline selection: Although FT-Transformer and TabNet are reviewed in Section 2.2, they are excluded from the main comparison because FT-Transformer's $O(D^2)$ self-attention incurs prohibitive compute and memory overhead on 215-dimensional million-scale credit pipelines (violating real-time gateway SLAs), and TabNet suffers from sequential multi-step latency. Moreover, Gorishniy et al. [15,25] demonstrated that TabM consistently outperforms both FT-Transformer and TabNet in accuracy and throughput, making TabM a stronger and more practical comparator. Core hyperparameters for HardMonotonicRiskNet are listed in Table 2 (baseline specifications are detailed in Appendix A).

**Table 2**

Core architecture and hyperparameter specifications of HardMonotonicRiskNet.

| Module / Hyperparameter | Symbol | Architecture / Value | Activation / Regularization | Functional Description |
| --- | --- | --- | --- | --- |
| Input dimension | $D$ | Proprietary:215 / Lending Club: 102 | — | Static credit risk features |
| Discretization | $T$ | 20 ($n_{\text{bins}}$) | Piecewise linear | Emulates GBDT histogram local |

| Module / Hyperparameter | Symbol | Architecture / Value | Activation / Regularization | Functional Description |
|---|---|---|---|---|
| resolution | | | interpolation | step thresholds |
| Encoder hidden layer 1 | $h^{(1)}$ | 128 | *ReLU* / Dropout($p$=0.5) | Shallow nonlinear abstraction and overfitting control |
| Latent bottleneck dimension | $d_{\text{st}}, d_s, d_{\text{lt}}$ | 64,64,64 | Linear pass-through | Subspace bottleneck representations |
| Short-term risk head | $H_{\text{st}}$ | 128→64→1 | *ReLU→ Linear* | Outputs baseline short-term $\text{logit}_{st}$ |
| Long-term incremental head | $H_{\Delta}$ | 128→64→1 | *ReLU→softplus* | Outputs non-negative marginal increment |
| Orthogonal penalty weight | $\lambda_{\text{orth}}$ | Lending Club / Proprietary 0.5/0.15 | Batch CKA penalty | Mitigates negative transfer and promotes subspace decorrelation |
| Optimizer and learning rate | — | AdamW<br>LR = $5 \times 10^{-4}$ | Public / Proprietary Weight Decay = 0.1/0.5 | Batch size $B$=512, Patience=20 |

### *5.1.3. Evaluation metrics*

We adopt a four-dimensional evaluation suite: (1) Discrimination: Area Under the ROC Curve (AUC) and Kolmogorov-Smirnov (KS) statistic, defined as $\text{KS} = \max|\text{F}_{\text{pos}}(p) - \text{F}_{\text{neg}}(p)|$, where $\text{F}_{\text{pos}}(p)$ and $\text{F}_{\text{neg}}(p)$ are the empirical CDFs of positive and negative samples; (2) Calibration: LogLoss, a strictly proper scoring rule [46] that jointly evaluates ranking and posterior probability calibration; (3) Consistency: cross-horizon violation rate (VR, Definition 3); and (4) Computational efficiency: trainable parameter count, training time, and single-request P99 inference latency (Section 5.5).

## *5.2. Main experimental results and comparative analysis*

Tables 3 and 4 report the mean and standard deviation across 10 independent random seeds on the Lending Club and proprietary OOT test sets.

**Table 3**

Performance comparison on the Lending Club OOT test set (mean and standard deviation over 10 seeds).

| Model | MOB3 AUC(↑) | MOB3 KS (↑) | MOB3 LogLoss(↓) | MOB6 AUC(↑) | MOB6 KS (↑) | MOB6 LogLoss(↓) | VR (↓) |
|---|---|---|---|---|---|---|---|
| Independent LightGBM | 0.7313 (0.0008) | 0.3454 (0.0030) | 0.0555 (0.0000) | **0.7276 (0.0005)** | **0.3366 (0.0023)** | **0.1169 (0.0001)** | 0.32% (0.02%) |
| Independent MLP | 0.7141 (0.0027) | 0.3144 (0.0041) | 0.0564 (0.0001) | 0.7159 (0.0021) | 0.3175 (0.0036) | 0.1181 (0.0002) | 0.29% (0.17%) |
| BaseMTL | 0.7228 (0.0043) | 0.3311 (0.0078) | 0.0559 (0.0001) | 0.7167 (0.0031) | 0.3186 (0.0057) | 0.1181 (0.0002) | 0.07% (0.18%) |
| BaseMTL + SoftPenalty ($\lambda = 0.5$) | 0.7218 (0.0027) | 0.3301 (0.0076) | 0.0560 (0.0001) | 0.7171 (0.0024) | 0.3197 (0.0042) | 0.1181 (0.0002) | 0.03% (0.08%) |
| BaseMTL + SoftPenalty ($\lambda = 5$) | 0.7230 (0.0033) | 0.3334 (0.0068) | 0.0560 (0.0001) | 0.7166 (0.0032) | 0.3197 (0.0044) | 0.1181 (0.0002) | **0.00% (0.00%)** |
| PLE-MTL | 0.7186 (0.0038) | 0.3216 (0.0072) | 0.0563 (0.0002) | 0.7206 (0.0021) | 0.3209 (0.0047) | 0.1175 (0.0002) | 0.71% (0.25%) |

| Model | MOB3<br>AUC(↑) | MOB3<br>KS (↑) | MOB3<br>LogLoss(↓) | MOB6<br>AUC(↑) | MOB6<br>KS (↑) | MOB6<br>LogLoss(↓) | VR (↓) |
|---|---|---|---|---|---|---|---|
| TabM-MTL | 0.7289<br>(0.0012) | 0.3424<br>(0.0052) | 0.0559<br>(0.0001) | 0.7157<br>(0.0012) | 0.3161<br>(0.0021) | 0.1181<br>(0.0001) | **0.00%**<br>**(0.00%)** |
| Nnet-survival | 0.7226<br>(0.0022) | 0.3334<br>(0.0045) | 0.0560<br>(0.0001) | 0.7183<br>(0.0014) | 0.3221<br>(0.0021) | 0.1180<br>(0.0002) | **0.00%**<br>**(0.00%)** |
| HardMonotonicRiskNet | **0.7360***<br>**(0.0020)** | **0.3478**<br>**(0.0043)** | **0.0553***<br>**(0.0001)** | 0.7226<br>(0.0014) | 0.3257<br>(0.0030) | 0.1177<br>(0.0003) | **0.00%***<br>**(0.00%)** |

*Note:* Bold indicates the best value in each column; * denotes a statistically significant improvement over LightGBM (two-sided paired Wilcoxon signed-rank test across 10 random seeds, $p < 0.05$).

**Table 4**

Performance comparison on the proprietary commercial credit OOT test set (mean and standard deviation over 10 seeds).

| Model | MOB3<br>AUC(↑) | MOB3<br>KS(↑) | MOB3<br>LogLoss(↓) | MOB6<br>AUC(↑) | MOB6<br>KS(↑) | MOB6<br>LogLoss(↓) | VR (↓) |
|---|---|---|---|---|---|---|---|
| Independent LightGBM | 0.8572<br>(0.0005) | 0.5729<br>(0.0019) | 0.2198<br>(0.0003) | 0.7852<br>(0.0008) | 0.4337<br>(0.0016) | 0.3269<br>(0.0004) | 7.15%<br>(0.38%) |
| Independent MLP | 0.8520<br>(0.0009) | 0.5672<br>(0.0021) | 0.2090<br>(0.0017) | 0.7772<br>(0.0011) | 0.4218<br>(0.0027) | 0.3200<br>(0.0020) | 4.93%<br>(1.98%) |
| BaseMTL | 0.8516<br>(0.0014) | 0.5662<br>(0.0042) | 0.2096<br>(0.0020) | 0.7791<br>(0.0015) | 0.4255<br>(0.0021) | 0.3184<br>(0.0016) | 0.18%<br>(0.15%) |
| BaseMTL + SoftPenalty<br>($\lambda = 0.5$) | 0.8514<br>(0.0015) | 0.5648<br>(0.0051) | 0.2096<br>(0.0023) | 0.7793<br>(0.0011) | 0.4259<br>(0.0025) | 0.3182<br>(0.0014) | 0.04%<br>(0.06%) |
| BaseMTL + SoftPenalty<br>($\lambda = 5$) | 0.8510<br>(0.0015) | 0.5653<br>(0.0041) | 0.2092<br>(0.0021) | 0.7787<br>(0.0011) | 0.4245<br>(0.0023) | 0.3182<br>(0.0013) | 0.00%<br>(0.01%) |
| PLE-MTL | 0.8536<br>(0.0011) | 0.5687<br>(0.0045) | 0.2082<br>(0.0016) | 0.7821<br>(0.0016) | 0.4292<br>(0.0027) | 0.3180<br>(0.0015) | 3.67%<br>(3.10%) |
| TabM-MTL | 0.8522<br>(0.0012) | 0.5620<br>(0.0016) | 0.2093<br>(0.0024) | 0.7825<br>(0.0010) | 0.4335<br>(0.0019) | 0.3169<br>(0.0021) | **0.00%**<br>**(0.00%)** |
| Nnet-survival | 0.8516<br>(0.0015) | 0.5664<br>(0.0044) | 0.2092<br>(0.0026) | 0.7777<br>(0.0016) | 0.4223<br>(0.0032) | 0.3191<br>(0.0021) | **0.00%**<br>**(0.00%)** |
| HardMonotonicRiskNet | **0.8593**<br>**(0.0026)** | **0.5783***<br>**(0.0055)** | **0.2067***<br>**(0.0034)** | **0.7882***<br>**(0.0023)** | **0.4423***<br>**(0.0030)** | **0.3130***<br>**(0.0027)** | **0.00%***<br>**(0.00%)** |

*Note:* Bold indicates the best value in each column; * denotes a statistically significant improvement over LightGBM (two-sided paired Wilcoxon signed-rank test across 10 random seeds, $p < 0.05$).

Key empirical findings:

(1) Logical inversion in independent single-task models: Both independent LightGBM and independent MLP pairs suffer severe probability inversions due to lack of cross-horizon consistency awareness (LightGBM exhibits a 7.15% VR on the proprietary dataset, corresponding to approximately 3305 conflicting predictions).

(2) Gradient conflict and tuning fragility in soft-constrained MTL: BaseMTL + SoftPenalty exhibits severe sensitivity: on the proprietary dataset, at $\lambda = 0.5$, out-of-sample violations persist (VR=0.04%); increasing $\lambda$ to 5.0 eliminates violations at the cost of gradient conflict, degrading AUC.

(3) Degradation mechanisms in survival and ensemble baselines: Nnet-survival guarantees monotonicity via multiplicative hazards but suffers from chained gradient attenuation ($\frac{\partial F_k}{\partial \theta} \propto \prod_{m<k}(1 - h_m) \frac{\partial h_k}{\partial \theta}$), resulting in inferior MOB6 AUC. Notably, although TabM-MTL uses unconstrained dual heads (Appendix Table A.5), its empirical VR reaches 0.00% due to variance reduction across 16 implicit ensemble streams and the base-rate gap between MOB3 and MOB6. However, this lacks a global mathematical guarantee and exacerbates negative transfer in the shared backbone, causing TabM's Lending Club MOB6 AUC to drop to 0.7157 and yielding inferior proprietary LogLoss (0.2093/0.3169 vs. our 0.2067/0.3130). PLE-MTL yields moderate accuracy with a 3.67% VR on the proprietary set.

(4) Boundary analysis under extreme class imbalance: On Lending Club, while HardMonotonicRiskNet significantly outperforms LightGBM on MOB3 AUC (0.7360 vs. 0.7313) and leads all deep baselines in discrimination across both horizons, its MOB6 AUC (0.7226) and KS (0.3257) trail LightGBM (0.7276 and 0.3366), with slightly higher LogLoss. Two mechanisms explain this: first, Lending Club's 0.99% MOB3 positive rate introduces higher estimation variance into the short-term anchor $\text{logit}_{\text{st}}$, exerting a mild regularizing drag on MOB6 ranking via the additive monotonic link; second, LightGBM retains an advantage in isolating sparse minority-class pockets via greedy orthogonal splits in low signal-to-noise regimes. Nevertheless, within a single end-to-end architecture with native 0.00% VR, HardMonotonicRiskNet achieves statistically significant gains over LightGBM on the 215-dimensional commercial dataset.

(5) Pareto dominance among deep baselines and commercial-scale superiority: By combining Direct PLE (mitigating spectral bias), tri-branch CKA decorrelation (suppressing negative transfer), and the additive softplus head (guaranteeing $\text{VR} \equiv 0.00\%$ via an identity gradient highway $\frac{\partial \text{logit}_{\text{lt}}}{\partial \text{logit}_{\text{st}}} \equiv 1.0$), HardMonotonicRiskNet dominates all deep learning baselines in discrimination and consistency across both datasets (achieving full Pareto dominance across all metrics on the commercial dataset), and outperforms thoroughly tuned LightGBM on the high-dimensional commercial dataset while completely eliminating the tree ensemble's 7.15% inversion rate.

### *5.3. Ablation study*

To isolate the marginal contribution of each architectural component, we evaluate six variants (M0–M5) on the proprietary test set under identical training hyperparameters, reporting the mean and standard deviation across 10 independent random seeds (Table 5). Specifically, the evaluated configurations comprise: M0 (Base MTL), M1 (Base MTL + HM-Head), M2 (Base

MTL + HM-Head + Tri-Disent.), M3 (Base MTL + HM-Head + Direct-PLE, without Tri-Disent.), M4 (full model with Vector-PLE), and M5 (HardMonotonicRiskNet, the full model with Direct-PLE).

**Table 5**

Ablation study results on the proprietary OOT test set (bold indicates best performance).

| Model Variant | Base MTL | HM-Head | Tri-Disent. | PLE | MOB3 AUC (↑) | MOB3 KS (↑) | MOB3 LogLoss(↓) | MOB6 AUC (↑) | MOB6 KS (↑) | MOB6 LogLoss(↓) | VR |
|---|---|---|---|---|---|---|---|---|---|---|---|
| M0<br>(Base MTL) | ✓ | — | — | — | 0.8516<br>(0.0014) | 0.5662<br>(0.0042) | 0.2096<br>(0.0020) | 0.7791<br>(0.0015) | 0.4255<br>(0.0021) | 0.3184<br>(0.0016) | 0.18%<br>(0.15%) |
| M1<br>(+ HM-Head) | ✓ | ✓ | — | — | 0.8522<br>(0.0014) | 0.5678<br>(0.0042) | 0.2090<br>(0.0017) | 0.7798<br>(0.0012) | 0.4273<br>(0.0025) | 0.3179<br>(0.0013) | **0.00%**<br>**(0.00%)** |
| M2<br>(+ Tri-Disent.) | ✓ | ✓ | ✓ | — | 0.8519<br>(0.0011) | 0.5662<br>(0.0022) | 0.2109<br>(0.0012) | 0.7808<br>(0.0011) | 0.4280<br>(0.0018) | 0.3166<br>(0.0017) | **0.00%**<br>**(0.00%)** |
| M3<br>(+ Direct-PLE) | ✓ | ✓ | — | ✓ | 0.8577<br>(0.0021) | 0.5736<br>(0.0042) | 0.2061<br>(0.0021) | 0.7870<br>(0.0018) | 0.4394<br>(0.0028) | 0.3128<br>(0.0017) | **0.00%**<br>**(0.00%)** |
| M4<br>(Vector-PLE) | ✓ | ✓ | ✓ | ✓ | 0.8590<br>(0.0022) | 0.5777<br>(0.0030) | **0.2047**<br>**(0.0036)** | 0.7880<br>(0.0024) | 0.4415<br>(0.0045) | **0.3111**<br>**(0.0024)** | **0.00%**<br>**(0.00%)** |
| M5<br>(HardMonotonicRiskNet) | ✓ | ✓ | ✓ | ✓ | **0.8593**<br>**(0.0026)** | **0.5783**<br>**(0.0055)** | 0.2067<br>(0.0034) | **0.7882**<br>**(0.0023)** | **0.4423**<br>**(0.0030)** | 0.3130<br>(0.0027) | **0.00%**<br>**(0.00%)** |

*Note:* ✓ denotes inclusion and — denotes exclusion; values represent mean (standard deviation) across 10 random seeds.

**Ablation attribution:** Adding HM-Head (M1 vs. M0) compresses VR from 0.18% to 0.00% while slightly improving discrimination and calibration on both horizons. Adding Tri-Disent. alone on raw standardized inputs (M2 vs. M1) improves MOB6 performance (AUC 0.7808, LogLoss 0.3166) by reducing subspace redundancy, albeit with a minor MOB3 trade-off. Adding Direct-PLE (M3 vs. M1) lifts MOB3/MOB6 AUC substantially to 0.8577/0.7870 (and lowers LogLoss to 0.2061/0.3128), confirming its ability to capture sharp local step thresholds. Crucially, comparing M5 against M3—both equipped with Direct-PLE and HM-Head, differing solely in Tri-Disent.—demonstrates that orthogonal disentanglement delivers consistent ranking gains atop a strong piecewise-linear encoder, lifting MOB3 AUC from 0.8577 to 0.8593, MOB3 KS from 0.5736 to 0.5783, MOB6 AUC from 0.7870 to 0.7882, and MOB6 KS from 0.4394 to 0.4423, while maintaining comparable LogLoss across both horizons (0.2067 vs. 0.2061 on MOB3 and 0.3130 vs. 0.3128 on MOB6, well within one standard deviation). Finally, comparing M4 (Vector-PLE) and M5 (Direct-PLE) reveals an informative accuracy–complexity trade-off. Because Vector-PLE feeds the full $D \times T$ bin-activation tensor directly into the first hidden layer, it captures fine-grained, bin-specific pairwise feature interactions, explaining its marginally lower LogLoss (0.2047/0.3111 vs. 0.2067/0.3130). In contrast, Direct-PLE compresses each feature's piecewise calibration into a scalar $\tilde{x}_j \in \mathbb{R}$ prior to cross-feature mixing; while this 1D bottleneck slightly trades off local bin-level interaction expressiveness, it acts as an effective structural regularizer against sparse tail overfitting, enabling M5 to achieve the highest overall ranking discrimination (MOB3/MOB6 AUC of 0.8593/0.7882, KS of 0.5783/0.4423, and $\text{VR} = 0.00\%$) while reducing first-layer parameters by 94.73%—establishing a superior Pareto balance for low-latency online banking gateways.

### *5.4. Hyperparameter sensitivity and subspace orthogonality verification*

To assess hyperparameter sensitivity and robustness, we conduct a 10-seed grid scan of the orthogonal regularization weight $\lambda_{\text{orth}} \in \{0.0,0.05,0.1,0.15,0.3,0.5,1.0,2.0,5.0,20.0\}$ on the proprietary validation set. Fig. 2 reports the cross-horizon averaged performance (mean across MOB3 and MOB6) with $\pm 1$ standard deviation bands across three evaluation dimensions.

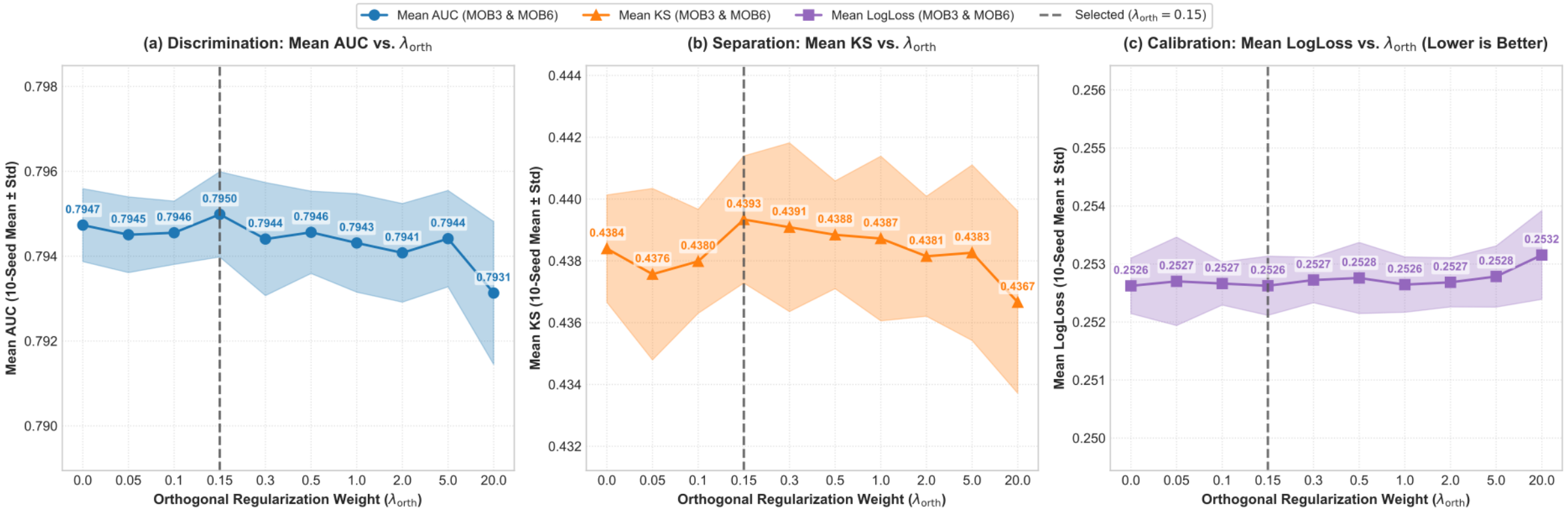

Fig. 2. Sensitivity of cross-horizon validation performance to $\lambda_{\text{orth}}$ on the proprietary dataset (10-seed mean $\pm$ std across MOB3 and MOB6): (a) Mean AUC, (b) Mean KS, and (c) Mean LogLoss. The dashed line indicates the selected setting ($\lambda_{\text{orth}} = 0.15$).

As illustrated in Fig. 2, HardMonotonicRiskNet exhibits strong stability across a wide range of regularization strengths. Over $\lambda_{\text{orth}} \in [0.0,5.0]$, the cross-horizon Mean AUC remains tightly bounded within 0.7941-0.7950, Mean KS stays within 0.4376-0.4393, and Mean LogLoss fluctuates minimally between 0.2526 and 0.2528. Consistent with an expected representation–disentanglement trade-off, setting $\lambda_{\text{orth}} = 0.0$ leaves residual redundancy across branches (AUC=0.7947, KS=0.4384), whereas an excessively large penalty ($\lambda_{\text{orth}} = 20.0$) over-constrains latent capacity and degrades all metrics (AUC drops to 0.7931, KS drops to 0.4367, and LogLoss rises to 0.2532). The intermediate setting $\lambda_{\text{orth}} = 0.15$ achieves the overall Pareto optimum across all three criteria, attaining the peak Mean AUC (0.7950), peak Mean KS (0.4393), and lowest Mean LogLoss (0.2526).

To directly verify that the tri-branch backbone achieves genuine representation disentanglement rather than merely acting as an extra capacity regularizer, we evaluate the unweighted mean pairwise Linear CKA ($\mathcal{L}_{\text{orth}}$, Eq. 12) across $(z_s, z_{\text{st}}, z_{\text{lt}})$ on the proprietary validation set under $\lambda_{\text{orth}} = 0.0$ (variant M3) and the optimal $\lambda_{\text{orth}} = 0.15$ (M5) over 10 random seeds (Fig. 3).

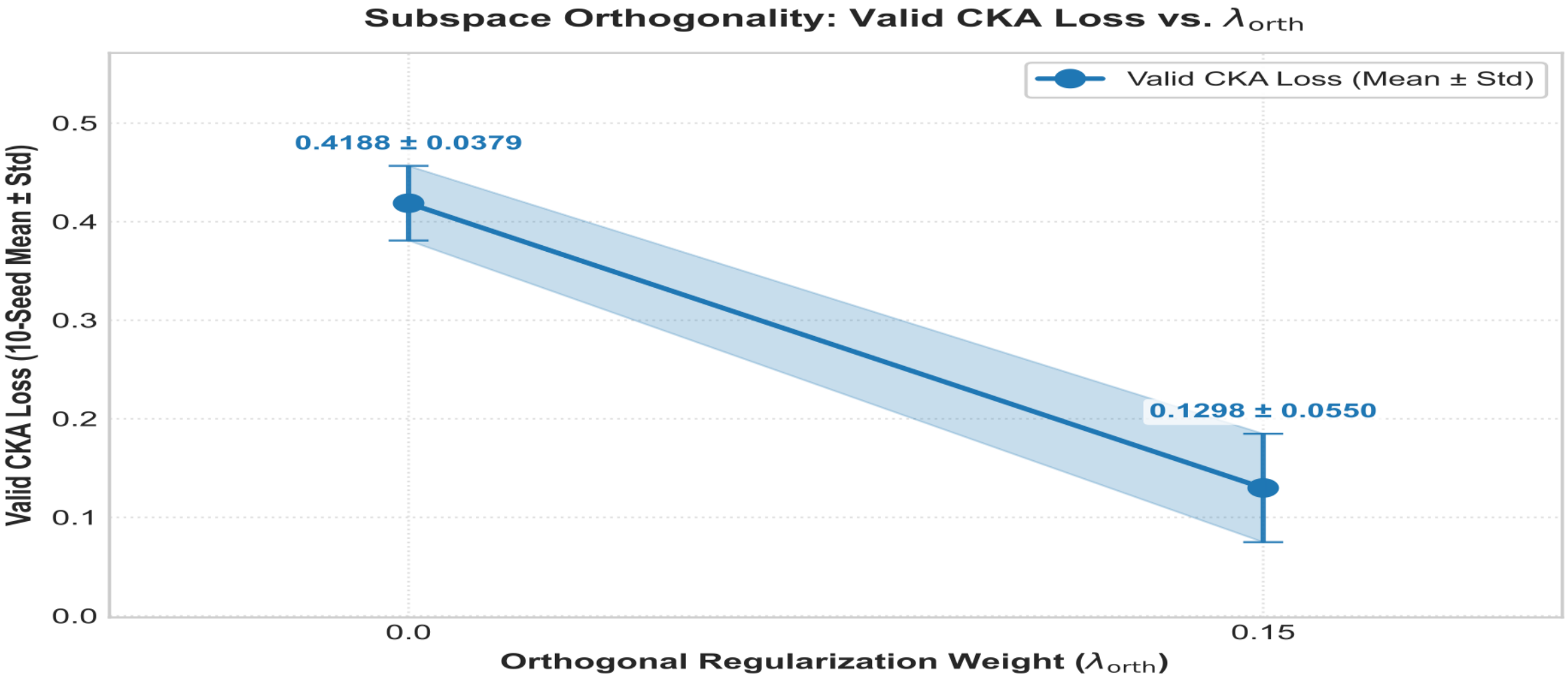

Fig. 3. Unweighted mean pairwise Linear CKA ($\mathcal{L}_{\text{orth}}$) across $(z_s, z_{\text{st}}, z_{\text{lt}})$ on the proprietary validation set under $\lambda_{\text{orth}} = 0.0$ vs. $0.15$ (10-seed mean $\pm$ std).

As shown in Fig. 3, without orthogonality regularization ($\lambda_{\text{orth}} = 0.0$), the three encoders exhibit substantial latent redundancy ($\mathcal{L}_{\text{orth}} = 0.4188 \pm 0.0379$), confirming that unconstrained private branches tend to collapse toward the shared creditworthiness space. Introducing $\lambda_{\text{orth}} = 0.15$ suppresses the mean pairwise CKA by 69.0% down to $0.1298 \pm 0.0550$, providing direct empirical evidence that the proposed penalty enforces effective linear decorrelation across the global, short-term, and long-term subspaces, thereby explaining the consistent performance gains of M5 over M3 in Table 5.

### *5.5. Computational efficiency and inference latency*

To validate practical feasibility for high-concurrency online banking gateways, Table 6 compares the parameter footprint, per-epoch training time, and single-request P99 inference latency across all evaluated paradigms on the 215-dimensional proprietary dataset under a unified single-threaded CPU execution profile (Apple M5 CPU, JAX/Flax, batch size = 1).

**Table 6**

Computational complexity and inference latency comparison on the 215-dimensional proprietary credit dataset.

| Model | Trainable Params | Training Time / Epoch (s) | Single-Request P99 Latency (ms) |
| --- | --- | --- | --- |
| Independent LightGBM | N/A (Trees) | N/A (13.56s total) | 0.3952 |

| Model | Trainable Params | Training Time / Epoch (s) | Single-Request P99 Latency (ms) |
| --- | --- | --- | --- |
| Independent MLP | 71,938 | 0.8294 | 0.6917 |
| BaseMTL | 44,290 | 0.5148 | 0.5845 |
| PLE-MTL | 283,330 | 1.6344 | 1.6491 |
| TabM-MTL | 89,043 | 3.0625 | 0.9010 |
| Nnet-survival | 44,290 | 0.5444 | 0.5930 |
| HardMonotonicRiskNet | 128,869 | 1.2772 | 1.2687 |

Note: Values for Independent LightGBM and Independent MLP denote the combined parameter counts, training times, and sequential inference latencies of the separate MOB3 and MOB6 models. Single-request P99 latency is measured over 1000 consecutive single-sample forward passes.

As shown in Table 6, HardMonotonicRiskNet strikes an effective balance between capacity and serving speed. Its 128,869 parameters are 54.5% fewer than PLE-MTL (283,330), while its training time (1.2772 s/epoch) is 2.4 times faster than TabM-MTL (3.0625 s/epoch), which incurs heavy runtime overhead from evaluating 16 implicit ensemble streams. Crucially, HardMonotonicRiskNet achieves a single-request P99 latency of 1.2687 ms—satisfying stringent online credit gateway SLAs while delivering superior accuracy and 0.00% monotonic violations.

# 6. Deployment, regulatory compliance, and expert system integration

To satisfy stringent Basel capital adequacy and algorithmic explainability mandates, HardMonotonicRiskNet is embedded as the core inference engine within a bank-wide end-to-end credit approval expert system.

## *6.1. End-to-end expert system integration architecture*

As shown in Fig. 4, the intelligent credit approval expert system forms a three-tier closed-loop architecture:

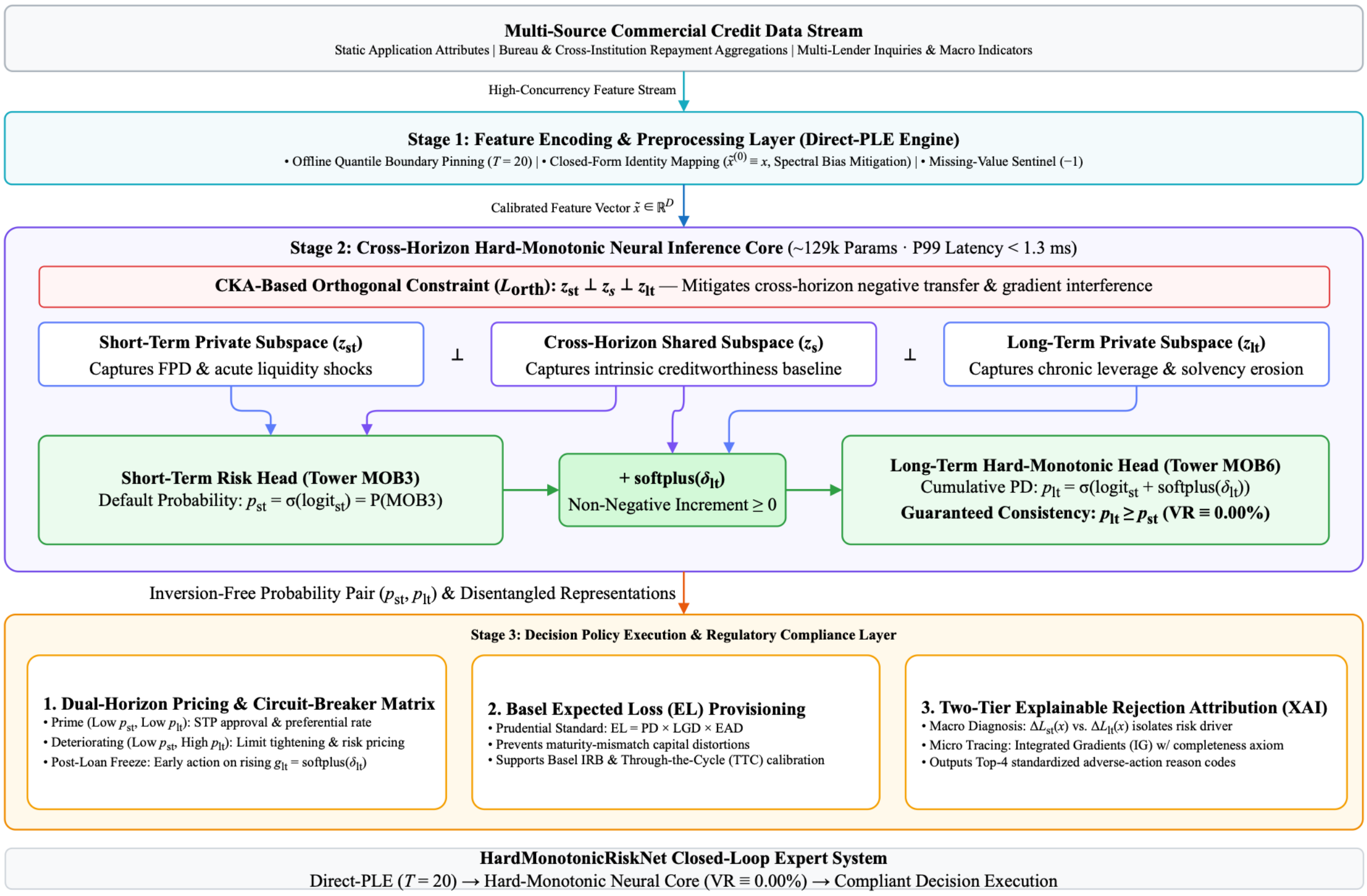

Fig. 4. End-to-end integration architecture of the intelligent credit approval expert decision system.

(1) Data ingestion and feature pre-encoding layer: Receives real-time borrower application data and credit bureau multi-platform inquiry records, performing scalar Direct PLE mapping using offline-fixed quantile boundaries with automatic sentinel routing for missing values. Owing to its scalar-preserving Direct PLE and lightweight three-branch MLP backbone, HardMonotonicRiskNet maintains a compact footprint of approximately 129k trainable parameters on the 215-dimensional dataset. Benchmarking under a resource-constrained single-threaded CPU execution profile (Apple M5 CPU, JAX/Flax, batch size = 1) confirms that forward inference latency remains consistently below 1.3 ms (P99), demonstrating ample computational headroom for millisecond-level online credit gateway SLAs.

(2) Cross-horizon hard-monotonic neural inference core: Projects borrower features into mutually orthogonal subspaces ($\mathrm{z}_{\text{st}} \perp \mathrm{z}_s \perp \mathrm{z}_{\text{lt}}$) and generates probabilistically coherent pairs ($P(\text{MOB6}) \geq P(\text{MOB3}),\ \text{VR} \equiv 0.00\%$).

(3) Policy execution and compliance control layer: Feeds calibrated default probabilities directly into downstream Basel capital provisioning engines, two-dimensional risk pricing matrices, and automated adverse-action explainability reports.

### *6.2. Basel expected loss provisioning*

Under the Basel II/III framework [47], expected credit loss provisioning ($\mathrm{EL} = \mathrm{PD} \times \mathrm{LGD} \times \mathrm{EAD}$) critically depends on well-calibrated Point-in-Time (PiT) probabilities of default (PD) across horizons. As a strictly proper scoring rule [46] that jointly evaluates ranking resolution and probability calibration, the superior LogLoss achieved by HardMonotonicRiskNet on the high-dimensional commercial dataset confirms reliable end-to-end PiT risk estimation. Crucially, under Federal Reserve SR 11-7 model risk management guidance [48], enforcing unconditional cross-horizon monotonicity ($\mathrm{VR} \equiv 0.00\%$) prevents illogical maturity-mismatch capital distortions—such as six-month cumulative loss provisions falling below three-month provisions—without resorting to smoothness-breaking post-hoc truncation. Moreover, the strictly positive marginal increment naturally aligns with prudential regulatory conservatism against capital under-provisioning, establishing a coherent and differentiable foundation for Internal Ratings-Based (IRB) rating assignment and Through-the-Cycle (TTC) calibration.

### *6.3. Two-tier explainable reject-reason attribution*

To comply with the U.S. Fair Credit Reporting Act (FCRA) and EU GDPR Article 22 mandates requiring principal adverse-action reasons for automated credit denials, we exploit the orthogonal tri-branch representation and additive monotonic topology $\mathrm{logit}_{\mathrm{lt}}(x) = \mathrm{logit}_{\mathrm{st}}(x) + g_{\mathrm{lt}}(x)$ (where $g_{\mathrm{lt}}(x) \equiv \mathrm{softplus}(\delta_{\mathrm{lt}}(x)) > 0$) to build a two-tier directional attribution mechanism ("macro mechanism diagnosis → micro feature tracing"):

Macro mechanism diagnosis: Using the median feature vector of prime non-default borrowers x' as the reference baseline, we compute the short-term baseline excess $\Delta L_{\mathrm{st}}(x) = \mathrm{logit}_{\mathrm{st}}(x) - \mathrm{logit}_{\mathrm{st}}(x')$ and the long-term marginal deterioration excess $\Delta L_{\mathrm{lt}}(x) = g_{\mathrm{lt}}(x) - g_{\mathrm{lt}}(x')$. Because $z_{\mathrm{st}} \perp z_s \perp z_{\mathrm{lt}}$, $\Delta L_{\mathrm{st}}(x)$ and $\Delta L_{\mathrm{lt}}(x)$ isolate short-term acute default elevation from long-term incremental deterioration. If $\Delta L_{\mathrm{st}}(x) \geq \Delta L_{\mathrm{lt}}(x)$, the denial is diagnosed as "elevated short-term acute liquidity shock or fraud risk"; otherwise, it is diagnosed as "medium-to-long-term leverage imbalance and solvency exhaustion."

Micro feature tracing: Selecting the dominant target function $F_*(x) \in \{\mathrm{logit}_{\mathrm{st}}(x), g_{\mathrm{lt}}(x)\}$, we apply Integrated Gradients [49] from baseline $x'$:

$$\mathrm{Attr}_j(x) \approx (x_j - x'_j) \times \frac{1}{m} \sum_{k=1}^{m} \left. \frac{\partial F_*(\tilde{x})}{\partial x_j} \right|_{\tilde{x} = x' + \frac{k}{m}(x - x')} \tag{20}$$

By the completeness axiom, $\sum_{j=1}^{D} \text{Attr}_j(x) = F_*(x) - F_*(x')$, where $\text{Attr}_j(x) > 0$ indicates risk-increasing drivers. Using m = 50 integration steps achieves < 1% numerical approximation error. The top-4 positive-attribution features (e.g., excessive bureau inquiries, over-limit utilization) are automatically mapped to standardized regulatory adverse-action reason codes.

Qualitative Illustrative Case Analysis on Lending Club OOT Samples. To qualitatively illustrate how the proposed two-tier attribution mechanism operates in practice and verify its numerical integration stability, we construct the reference baseline $x'$ using the median feature vector of non-default borrowers ($y_{\text{st}} = 0, y_{\text{lt}} = 0$) in the Lending Club training set and examine two representative defaulted loans from the chronological OOT test set (Table 7). Rather than serving as a full-population quantitative XAI benchmark, these cases are selected to demonstrate the framework's structural routing between short-term acute shocks and long-term solvency erosion. Computing Integrated Gradients with $m = 50$ interpolation steps yields numerical completeness errors of 0.1643% for Case A and 0.3042% for Case B (both well below the $1\%$ tolerance threshold).

**Table 7**

Qualitative illustration of two-tier explainable rejection attribution on representative Lending Club OOT default cases.

| Case ID<br>(Ground Truth) | Predicted PD<br>($\hat{p}_{\text{st}}/\hat{p}_{\text{lt}}$) | Macro Diagnosis<br>($\Delta L_{\text{st}}$ vs. $\Delta L_{\text{lt}}$) | Top-4 Positive IG Features<br>(Attribution Share) | Mapped Regulatory Reason |
| --- | --- | --- | --- | --- |
| Case A<br>(Early Default: $y_{\text{st}} = 1, y_{\text{lt}} = 1$) | 19.073% / 27.123% | Short-term acute shock<br>(+3.9385 > -0.3887) | 1.bc_open_to_buy(+11.17%)<br>2.mths_since_recent_inq (+8.25%)<br>3.total_rev_hi_lim (+8.22%)<br>4.mo_sin_old_il_acct (+7.62%) | 1.Insufficient remaining available credit on revolving bankcards (severe liquidity cushion depletion);<br>2.Too short an interval since the most recent hard credit inquiry (urgent credit-seeking distress);<br>3.Excessive aggregate revolving credit-limit exposure;<br>4.Insufficient length of established bank installment credit history (limited long-term repayment record) |
| Case B<br>(Late Default: $y_{\text{st}} = 0, y_{\text{lt}} = 1$) | 0.008% / 0.041% | Long-term solvency erosion<br>(-4.0183 < +0.7501) | 1.lti (+81.13%)<br>2.pti (+15.70%)<br>3.mths_since_recent_inq (+0.90%)<br>4.addr_state_woe (+0.59%) | 1.Severely overloaded loan-to-income (LTI) ratio;<br>2.Excessive monthly payment-to-income (PTI) ratio relative to verified income;<br>3.Too short an interval since the most recent hard credit inquiry (elevated credit-seeking pressure);<br>4. Elevated regional macroeconomic risk exposure (geographic WOE indicator; subject to fair-lending review) |

As illustrated in Table 7, the two-tier framework qualitatively distinguishes distinct temporal

risk mechanisms:

(1) Short-term acute shock (Case A): Because $\Delta L_{\text{st}}(x) = 3.9385$ exceeds $\Delta L_{\text{lt}}(x) = -0.3887$, the macro diagnostic layer routes micro-level attribution to $\text{logit}_{\text{st}}(x)$. Integrated Gradients identify bc_open_to_buy (+11.17%) and mths_since_recent_inq (+8.25%) as the dominant risk drivers, directly supporting immediate adverse-action reason reporting under FCRA/GDPR.

(2) Latent long-term deterioration (Case B): Although the borrower exhibits moderate short-term risk ($\hat{p}_{\text{st}} = 0.008\%$), the marginal increment head yields a pronounced upward shift ($\Delta L_{\text{lt}}(x) = 0.7501 > \Delta L_{\text{st}}(x) = \text{-}4.0183$), elevating cumulative MOB6 risk to $\hat{p}_{\text{lt}} = 0.041\%$. Attributing $\Delta L_{\text{lt}}(x)$ highlights structural leverage indicators (lti and pti), illustrating how HardMonotonicRiskNet bridges adverse-action explainability with the risk-based pricing and proactive post-loan monitoring rules detailed in Section 6.4.

### *6.4. Differentiated risk pricing and post-loan early warning*

Two-dimensional credit pricing matrix: Combining $P(\text{MOB3})$ and $P(\text{MOB6})$ enables granular underwriting: prime "low-P3, low-P6" (low short-term and low cumulative default risk) applicants receive Straight-Through Processing (STP) with higher credit limits and preferential rates, whereas latent-deterioration "low-P3, high-P6" applicants receive conservative limits, shorter tenors, and risk-adjusted floating rates.

Proactive post-loan circuit-breaking: The non-negative increment $g_{\text{lt}} = \text{softplus}(\delta_{\text{lt}})$ serves as a forward-looking probe for chronic financial deterioration. When monitoring detects rising $g_{\text{lt}}$ among active borrowers, the expert system can trigger preemptive credit-line freezes, suspend revolving drawdowns, and initiate early outreach months before actual delinquency occurs.

## 7. Conclusion, limitations, and future work

To address the tabular representation gap and cross-horizon monotonic probability inversion in consumer credit risk assessment, we proposed HardMonotonicRiskNet. By integrating Direct PLE with closed-form identity initialization, tri-branch orthogonal representation disentanglement, and a softplus hard-monotonic incremental head, the system bridges the gap between deep neural networks and tree ensembles while mathematically guaranteeing strict cross-horizon consistency ($\text{VR} \equiv 0.00\%$). Rigorous out-of-time experiments on Lending Club and a proprietary commercial credit dataset confirm its strong discriminative accuracy, calibration quality, and regulatory alignment.

Despite its promising performance, this study has three limitations. First, regarding data scope and feature modality, the proprietary dataset originates from a single licensed consumer finance institution and relies solely on static origination features without incorporating post-loan behavioral transaction sequences or macroeconomic covariates; thus, cross-institutional generalizability across shifting economic cycles warrants further validation, potentially through privacy-preserving federated fine-tuning across partner institutions. Second, under extreme class imbalance (e.g., Lending Club's 0.99% MOB3 positive rate), higher estimation variance in the short-term anchor $\text{logit}_{\text{st}}$ can exert a mild regularizing drag on the long-term head, and the strictly positive $\text{softplus}(\delta_{\text{lt}})$ mapping may introduce a minor calibration offset on ultra-low-risk borrowers—which, while aligning with prudential provisioning, can be readily neutralized via lightweight post-hoc decile intercept alignment for prime-tier pricing if required. Third, static offline quantile binning in Direct PLE lacks an online adaptive mechanism to update bin edges under severe covariate drift.

Future research directions include: (1) Lightweight multi-horizon lifecycle extension: generalizing the dual-horizon architecture to $K \geq 4$ cumulative horizons (e.g., MOB3 → MOB6 → MOB12 → MOB24). Per Corollary 1, the chained incremental head maintains strict $\mathcal{O}(K)$ inference complexity with lossless residual gradient flow; to avoid $\mathcal{O}(K^2)$ pairwise orthogonalization overhead across $K + 1$ subspaces, future work can adopt a Star-Topology Disentanglement scheme constraining each private horizon space $z_{t_k}$ to be orthogonal only to the central global space $z_s$ ($\sum_{k=1}^{K} \text{CKA}(z_s, z_{t_k})$), preserving $\mathcal{O}(K)$ training scalability. (2) Incorporating dynamic borrower transaction sequences via hybrid LSTM/Transformer-tabular expert systems. (3) Exploring latent-space Shapley attribution [50] alongside large-scale quantitative faithfulness evaluations across full OOT cohorts for deeper expert-system transparency.

## Data and code availability

The public Lending Club dataset used in this study is openly available on Kaggle at https://www.kaggle.com/datasets/wordsforthewise/lending-club. The proprietary commercial credit dataset cannot be shared publicly due to institutional confidentiality agreements and financial data privacy regulations. The complete source code for HardMonotonicRiskNet, baseline implementations, and the Lending Club preprocessing pipeline is publicly available on GitHub at https://github.com/sgxing/HardMonotonicRiskNet.

### Declaration of generative AI and AI-assisted technologies in the manuscript preparation process

During the preparation of this work, the author used Gemini in order to improve readability, refine academic phrasing, and verify manuscript consistency. After using this tool, the author reviewed and edited the content as needed and takes full responsibility for the content of the published article.

# Appendix A: Baseline Network Architectures and Hyperparameter Specifications

## Table A.1

Architecture and hyperparameter specifications of the MLP baseline.

| Category | Module/Hyperparameter | Symbol | Architecture / Value | Activation / Regularization | Functional Description |
| --- | --- | --- | --- | --- | --- |
| Network Layers | Input Layer | $x$ | Lending Club: 102-dim<br>Proprietary: 215-dim | — | Heterogeneous static continuous credit features |
| | Hidden Layer 1 | $\boldsymbol{h}^{(1)}$ | Linear(215→128) | *ReLU* / Dropout($p$=0.5) | High-dimensional nonlinear abstraction and overfitting control |
| | Hidden Layer 2 | $\boldsymbol{h}^{(2)}$ | Linear(128→64) | *ReLU* / Dropout($p$=0.5) | Information bottleneck compression and latent risk abstraction |
| | Output Layer | logits | Linear(64→1) | Linear→Sigmoid | Outputs unconstrained logit mapped to probability |
| Optimization | Optimization | — | AdamW | | Decoupled weight decay adaptive moment optimizer |
| | Base Learning Rate | $\eta$ | 0.0005 | Constant learning rate | Initial gradient step size |
| | Weight Decay | $\lambda_{\text{wd}}$ | Lending Club:0.1<br>Proprietary:0.5 | L2 regularization penalty | Constrains weight norm and improves generalization |
| | | | | | smoothness |
| | Batch Size | $B$ | 512 | Mini-batch gradient updates | Balances convergence speed and throughput |
| | Max Epochs | $E_{\text{max}}$ | 100 | Full dataset passes | Maximum training iteration limit |
| | Early Stopping | Patience | 20 | Monitors validation loss ($vl_{\text{st}}, vl_{\text{lt}}$) | Terminates and restores best weights after 20 stagnant epochs |
| | Loss Function | $\mathcal{L}_{\text{BCE}}$ | Binary cross-entropy | Sigmoid cross-entropy | Maximum likelihood optimization for binary credit default |

## Table A.2

Hyperparameter search space and optimal configurations of independent LightGBM baselines.

| Module Category | Hyperparameter | Parameter Name | Search Space / Grid | MOB3 Optimal (Lending Club / Proprietary) | MOB6 Optimal (Lending Club / Proprietary) | Mechanism and Physical Interpretation |
|---|---|---|---|---|---|---|
| Tree Structure | Max tree depth | max_depth | [3,4,5,6,7,8] | 6/6 | 4/7 | Controls interaction depth; shallow trees prevent overfitting |
| | Min samples per leaf | min_child_samples | [20, 50, 100, 200, 500] | 20/500 | 100/500 | Leaf smoothing constraint for sparse regions |
| | num_leaves | num_leaves | [7, 15, 31, 63, 127] and $<2^{\text{max_depth}}$ | 15/63 | 15/127 | Controls maximum leaf count per tree under the depth cap ($2^{\text{max_depth}}$), governing leaf-wise model complexity. |
| Regularization & Sampling | L2 regularization | reg_lambda | LogUniform (0.001,100) | 18.9366/ 4.0951 | 93.8182/ 1.1445 | Penalizes leaf weight norms to suppress |

| Module Category | Hyperparameter | Parameter Name | Search Space / Grid | MOB3 Optimal (Lending Club / Proprietary) | MOB6 Optimal (Lending Club / Proprietary) | Mechanism and Physical Interpretation |
|---|---|---|---|---|---|---|
| | | | | | | noise |
| | Feature fraction | colsample_bytree | [0.6,0.7,0.8,0.9,1] | 1.0/0.6 | 0.7/1.0 | Fraction of features sampled per tree to enhance diversity |
| | Sample fraction | subsample | [0.6, 0.7, 0.8, 0.9, 1.0] | 0.9/0.8 | 0.9/0.8 | Row subsampling ratio of training instances |
| | subsample_freq | subsample_freq | 1 | 1 | 1 | Bagging frequency (0 disables subsampling; 1 performs subsampling at every iteration) |
| Boosting & Early Stopping | Learning rate | learning_rate | 0.05 | 0.05 | 0.05 | Shrinkage step size per boosting iteration |
| | Max iterations | n_estimators | 1000 | Up to 1000 (early-stopped) | Up to 1000 (early-stopped) | Upper bound on boosting trees; truncated via early stopping |
| | Early stopping patience | early_stopping_rounds | 20 | 20 epochs | 20 epochs | Stops if validation loss does not improve for 20 rounds |
| | Loss function | loss | log_loss | Binary log-loss | Binary log-loss | Optimizes binary default log-likelihood |
| | Random seeds | random_state | 10 independent | Optimal params frozen | Optimal params frozen | Evaluates 10-seed |

| Module Category | Hyperparameter | Parameter Name | Search Space / Grid | MOB3 Optimal (Lending Club / Proprietary) | MOB6 Optimal (Lending Club / Proprietary) | Mechanism and Physical Interpretation |
| --- | --- | --- | --- | --- | --- | --- |
| | | | seeds | | | statistical variance |

**Table A.3**

Architecture and hyperparameter specifications of BaseMTL.

| Module Category | Component / Hyperparameter | Symbol / Specification | Activation / Normalization / Regularization | Design Description |
| --- | --- | --- | --- | --- |
| Input Layer | Static risk feature matrix | Proprietary: 215-dim / Lending Club: 102-dim | Z-Score standardization | Standardized static risk features |
| Shared Backbone | Shared projection and hidden state | Linear(215→128)<br>$h \in \mathbb{R}^{B \times 128}$ | *ReLU*<br>Dropout($p$=0.5) | Extracts shared global credit risk representations |
| Short-Term Tower (MOB3) | Hidden projection and output | Linear(128→64)<br>Linear(64→1)<br>$p_{\text{st}} = \sigma(\text{logit}_{\text{st}})$ | *ReLU*<br>Dropout(0.5)→ Linear → Sigmoid | Captures short-term willingness-to-pay and liquidity default |
| Long-Term Tower (MOB6) | Hidden projection and output | $\text{Linear}(128 \rightarrow 64)$<br>$\text{Linear}(64 \rightarrow 1)$<br>$p_{\text{lt}} = \sigma(\text{logit}_{\text{lt}})$ | *ReLU*<br>Dropout(0.5)→ Linear→Sigmoid | Captures medium-to-long-term leverage deterioration |
| Optimization & Training | Optimizer / Base LR / Weight Decay / Batch Size / Max Epochs / Patience / Monitor | AdamW<br>$\eta = 0.0005$<br>$\lambda_{\text{wd}} = 0.1$ (Lending Club)<br>$\lambda_{\text{wd}} = 0.5$(Proprietary)<br>$B = 512$<br>$B_{\text{eval}} = 1024$<br>$E_{\text{max}} = 100$<br>$P = 20$<br>$Val\ Total\ Loss$ | Constant LR, L2 weight decay, mini-batch shuffling | Strictly aligned with HardMonotonicRiskNet training protocol |
| Loss Design | Joint multi-task loss | $\mathcal{L}_{\text{total}} = \mathcal{L}_{\text{BCE}}(p_{\text{st}}, y_{\text{st}}) + \mathcal{L}_{\text{BCE}}(p_{\text{lt}}, y_{\text{lt}})$ | — | Joint binary cross-entropy across both horizons |

**Table A.4**

Architecture and hyperparameter specifications of Nnet-survival.

| Category | Parameter | Value | Description |
| --- | --- | --- | --- |
| Network Architecture | Shared backbone | 128 | Shared bottom representation width |
| | Hazard head hidden | 64 | Task-specific hazard head hidden width |
| | Dropout rate | 0.5 | Regularization for backbone overfitting control |
| Optimizer | Optimizer | AdamW | |
| | Base learning rate | 0.0005 | Aligned with HardMonotonicRiskNet learning rate |
| | Weight decay | 0.1(Lending Club)<br>0.5(Proprietary) | L2 regularization strength |
| Training Control | Batch size | 512 | Training and evaluation batch sizes |
| | Eval Batch size | 1024 | |
| | Max epochs | 100 | |
| | Patience | 20 | |

## Table A.5

Architecture and hyperparameter specifications of TabM-MTL.

| Category | Parameter | Value | Description |
| --- | --- | --- | --- |
| Discretization | $T$ | 20 | Emulates GBDT histogram local step thresholds |
| Network Capacity | Implicit ensemble size | 16 | Official recommended TabM ensemble stream count |
| | Backbone hidden dim | 128 | Wide-MLP capacity supporting 16 implicit streams |
| | Depth | 3 | 1 input projection + 2 hidden blocks + dual independent heads |
| | Dropout | 0.5 | |
| | Activation | ReLU | |
| Optimizer | Optimizer | AdamW | |
| | Base LR | 0.0005 | |
| | Weight Decay | 0.1(Lending Club)<br>0.5(Proprietary) | |
| Training Control | Batch Size | 512 | |
| | Eval Batch Size | 1024 | |
| | Max epochs | 100 | |
| | Patience | 20 | |

## Table A.6

Architecture and hyperparameter specifications of PLE-MTL.

| Category | Parameter | Value | Description |
| --- | --- | --- | --- |
| Network Architecture | Input dimension ($D_{\text{in}}$) | Proprietary: 215-dim / Lending Club: 102-dim | |
| | Extraction layers ($L$) | 1 | Classic single-layer CGC (Customized Gate Control) extraction |
| | Task-specific experts ($N_1, N_2$) | 2, 2 | dedicated experts each for MOB3 and MOB6 |
| | Shared experts ($N_s$) | 2 | shared experts for cross-horizon generalizable features |
| | Expert architecture | 128 | |
| | Gating router | $215 \rightarrow 4$, Softmax | 2 task gates routing across 4 experts (2 specific + 2 shared) |
| | Task towers | 64 | 2 independent prediction towers (MOB3, MOB6) |
| | Activation / Dropout | ReLU, 0.5 | Applied to expert networks and task towers |
| Optimization & Training | Optimizer | AdamW | |
| | Base LR | 0.0005 | |
| | Weight decay | 0.1(Lending Club) 0.5(Proprietary) | |
| | Batch size | 512 | Batch Size |
| | Max epochs | 100 | |
| | Patience | 20 | |
| Loss Design | Multi-task loss | Joint BCE | $\mathcal{L}_{\text{BCE}}(\text{MOB3}) + \mathcal{L}_{\text{BCE}}(\text{MOB6})$ |

# Appendix B: Complete Mathematical Proof of Theorem 2 (Equivalence to a Dynamic Non-Proportional Odds Model)

Let $\boldsymbol{x} \in X$ denote the borrower's feature vector at origination, $p_{\text{st}} = \sigma(\text{logit}_{\text{st}}(\boldsymbol{x}))$ denote the predicted short-term (MOB3) default probability, and the long-term (MOB6) cumulative default probability be generated by the non-negative softplus incremental head:

$$\text{logit}_{\text{lt}}(\boldsymbol{x}) = \text{logit}_{\text{st}}(\boldsymbol{x}) + \text{softplus}\left(\delta_{\text{lt}}(\boldsymbol{x})\right)$$

where $\delta_{\text{lt}}(\boldsymbol{x}) = H_{\Delta}(z_s, z_{\text{lt}}) \in \mathbb{R}$. We prove that this topology is mathematically equivalent to a dynamic non-proportional odds model:

(1) The cross-horizon odds ratio (OR) varies dynamically with borrower heterogeneity x, with closed-form solution $\text{OR}(\boldsymbol{x}) = 1 + \exp(\delta_{\text{lt}}(\boldsymbol{x})) > 1$;

(2) The implicitly induced discrete conditional interval hazard $h_2(\boldsymbol{x}) = P(Y_{\text{lt}} = 1 | Y_{\text{st}} = 0, \boldsymbol{x})$ is strictly bounded in (0, 1) with closed-form solution:

$$h_2(x) = \frac{p_{\text{st}}(\boldsymbol{x}) \cdot \exp\left(\delta_{\text{lt}}(\boldsymbol{x})\right)}{1 + p_{\text{st}}(\boldsymbol{x}) \cdot \exp\left(\delta_{\text{lt}}(\boldsymbol{x})\right)}.$$

## B.1. Preliminaries and notation

For any probability $p \in (0, 1)$, the odds and logit functions form a bijection:

$$\text{Odds}(p) \equiv \frac{p}{1 - p} \tag{B.1}$$

$$\text{logit}(p) \equiv \ln\left(\text{Odds}(p)\right) = \ln\left[\frac{p}{1 - p}\right] \tag{B.2}$$

$$\sigma\left(\text{logit}(p)\right) = \frac{1}{1 + \exp\left(-\text{logit}(p)\right)} = \frac{\text{Odds}(p)}{1 + \text{Odds}(p)} \tag{B.3}$$

The softplus activation is defined on $\mathbb{R}$ as:

$$\text{softplus}(u) \equiv \ln(1 + \exp(u)) \tag{B.4}$$

## B.2. Exponential transformation from logits to odds ratio

By Eqs. (B.2) and (15), the short-term and long-term log-odds satisfy:

$$\ln\left(\text{Odds}_{\text{st}}(\boldsymbol{x})\right) = \text{logit}_{\text{st}}(\boldsymbol{x}) \tag{B.5}$$

$$\ln\left(\text{Odds}_{\text{lt}}(\boldsymbol{x})\right) = \text{logit}_{\text{lt}}(\boldsymbol{x}) \tag{B.6}$$

Substituting Eq. (15) into Eq. (B.6) yields:

$$\ln\left(\text{Odds}_{\text{lt}}(\boldsymbol{x})\right) = \ln\left(\text{Odds}_{\text{st}}(\boldsymbol{x})\right) + \text{softplus}\left(\delta_{\text{lt}}(\boldsymbol{x})\right) \tag{B.7}$$

Exponentiating both sides:

$$\exp\left(\ln\left(\text{Odds}_{\text{lt}}(\boldsymbol{x})\right)\right) = \exp\left(\ln\left(\text{Odds}_{\text{st}}(x)\right) + \text{softplus}\left(\delta_{\text{lt}}(\boldsymbol{x})\right)\right) \tag{B.8}$$

$$\text{Odds}_{\text{lt}}(\boldsymbol{x}) = \text{Odds}_{\text{st}}(\boldsymbol{x}) \cdot \exp\left(\text{softplus}\left(\delta_{\text{lt}}(\boldsymbol{x})\right)\right) \tag{B.9}$$

Applying Eq. (B.4) and the inverse identity $\exp(\ln(\cdot)) \equiv \cdot$:

$$\exp\left(\text{softplus}\left(\delta_{\text{lt}}(\boldsymbol{x})\right)\right) = \exp\left(\ln\left(1 + \exp\left(\delta_{\text{lt}}(\boldsymbol{x})\right)\right)\right) \equiv 1 + \exp\left(\delta_{\text{lt}}(\boldsymbol{x})\right) \tag{B.10}$$

Substituting Eq. (B.10) into Eq. (B.9) gives the multiplicative odds recursion:

$$\text{Odds}_{\text{lt}}(\boldsymbol{x}) = \text{Odds}_{\text{st}}(\boldsymbol{x}) \cdot \left(1 + \exp\left(\delta_{\text{lt}}(\boldsymbol{x})\right)\right) \tag{B.11}$$

## B.3. Dynamic non-proportional odds property

Defining the cross-horizon odds ratio $\text{OR}(\text{x}) \equiv \text{Odds}_{\text{lt}}(\boldsymbol{x}) / \text{Odds}_{\text{st}}(\boldsymbol{x})$:

$$\mathrm{OR}(\boldsymbol{x}) \equiv \frac{\mathrm{Odds}_{\mathrm{lt}}(\boldsymbol{x})}{\mathrm{Odds}_{\mathrm{st}}(\boldsymbol{x})} = 1 + \exp\left(\delta_{\mathrm{lt}}(\boldsymbol{x})\right) \tag{B.12}$$

Unlike classical proportional odds models where $\mathrm{OR}(\mathrm{x}) \equiv \theta$ is constant across individuals, $\delta_{\mathrm{lt}}(x) = H_{\Delta}(z_s, z_{\mathrm{lt}})$ is nonlinearly parameterized by the neural network, allowing $\mathrm{OR}(x)$ to adapt smoothly to borrower heterogeneity. Moreover, since $\exp(\delta_{\mathrm{lt}}(\boldsymbol{x})) > 0$ for all $\delta_{\mathrm{lt}}(x) \in \mathbb{R}$:

$$\mathrm{OR}(\boldsymbol{x}) = 1 + \exp\left(\delta_{\mathrm{lt}}(\boldsymbol{x})\right) > 1\ , \forall\, \boldsymbol{x} \in X \tag{B.13}$$

confirming that Eq. (15) constructs a strictly order-preserving dynamic non-proportional odds model.

### B.4. Analytical derivation of the implicit interval conditional hazard

In discrete-time survival analysis, under the temporal subset condition $Y_{\mathrm{st}} = 1 \Rightarrow Y_{\mathrm{lt}} = 1$, the interval conditional hazard $h_2(\boldsymbol{x})$ for default occurring between MOB3 and MOB6 given survival past MOB3 is:

$$h_2(\boldsymbol{x}) \equiv P(Y_{\mathrm{lt}} = 1 | Y_{\mathrm{st}} = 0, \boldsymbol{x}) = \frac{p_{\mathrm{lt}}(\boldsymbol{x}) - p_{\mathrm{st}}(\boldsymbol{x})}{1 - p_{\mathrm{st}}(\boldsymbol{x})} \tag{B.14}$$

Rewriting in terms of complementary survival probabilities:

$$h_2(\boldsymbol{x}) = 1 - \frac{1 - p_{\mathrm{lt}}(\boldsymbol{x})}{1 - p_{\mathrm{st}}(\boldsymbol{x})} \tag{B.15}$$

Using Eq. (B.3):

$$1 - p_{\mathrm{st}}(\boldsymbol{x}) = \frac{1}{1 + \mathrm{Odds}_{\mathrm{st}}(\boldsymbol{x})} \tag{B.16}$$

$$1 - p_{\mathrm{lt}}(\boldsymbol{x}) = \frac{1}{1 + \mathrm{Odds}_{\mathrm{lt}}(\boldsymbol{x})} = \frac{1}{1 + \mathrm{Odds}_{\mathrm{st}}(\boldsymbol{x}) \cdot \mathrm{OR}(\boldsymbol{x})} \tag{B.17}$$

Substituting Eqs. (B.16)–(B.17) into Eq. (B.15):

$$h_2(\boldsymbol{x}) = 1 - \frac{1 + \mathrm{Odds}_{\mathrm{st}}(\boldsymbol{x})}{1 + \mathrm{Odds}_{\mathrm{st}}(\boldsymbol{x}) \cdot \mathrm{OR}(\boldsymbol{x})} = \frac{\mathrm{Odds}_{\mathrm{st}}(\boldsymbol{x}) \cdot (\mathrm{OR}(\boldsymbol{x}) - 1)}{1 + \mathrm{Odds}_{\mathrm{st}}(\boldsymbol{x}) \cdot \mathrm{OR}(\boldsymbol{x})} \tag{B.18}$$

Using $\mathrm{OR}(\boldsymbol{x}) - 1 = \exp(\delta_{\mathrm{lt}}(\boldsymbol{x}))$ from Eq. (B.12):

$$h_2(\boldsymbol{x}) = \frac{\mathrm{Odds}_{\mathrm{st}}(\boldsymbol{x}) \cdot \exp(\delta_{\mathrm{lt}}(\boldsymbol{x}))}{1 + \mathrm{Odds}_{\mathrm{st}}(\boldsymbol{x}) \cdot (1 + \exp(\delta_{\mathrm{lt}}(\boldsymbol{x})))} \tag{B.19}$$

Substituting $Odds_{st}(x) = p_{st}(x) / (1 - p_{st}(x))$ and multiplying both numerator and denominator by $(1 - p_{st}(x))$:

Numerator $= [\, p_{\text{st}}(\boldsymbol{x}) / (1 - p_{\text{st}}(\boldsymbol{x}))\,] \cdot \exp(\delta_{\text{lt}}(\boldsymbol{x})) \cdot (1 - p_{\text{st}}(\boldsymbol{x})) = p_{\text{st}}(\boldsymbol{x}) \cdot \exp(\delta_{\text{lt}}(\boldsymbol{x}))$

$$
\begin{aligned}
\text{Denominator} &= [\,1 + (p_{\text{st}}(\boldsymbol{x})/(1 - p_{\text{st}}(\boldsymbol{x}))) \cdot (1 + \exp(\delta_{\text{lt}}(\boldsymbol{x})))] \cdot (1 - p_{\text{st}}(\boldsymbol{x})) \\
&= (1 - p_{\text{st}}(\boldsymbol{x})) + p_{\text{st}}(\boldsymbol{x}) \cdot [1 + \exp(\delta_{\text{lt}}(\boldsymbol{x}))\,] \\
&= 1 - p_{\text{st}}(\boldsymbol{x}) + p_{\text{st}}(\boldsymbol{x}) + p_{\text{st}}(x) \cdot \exp(\delta_{\text{lt}}(\boldsymbol{x})) \\
&= 1 + p_{\text{st}}(\boldsymbol{x}) \cdot \exp(\delta_{\text{lt}}(\boldsymbol{x}))
\end{aligned}
$$

Combining numerator and denominator yields the closed-form hazard:

$$
h_2(x) = \frac{p_{\text{st}}(\boldsymbol{x}) \cdot \exp(\delta_{\text{lt}}(\boldsymbol{x}))}{1 + p_{\text{st}}(\boldsymbol{x}) \cdot \exp(\delta_{\text{lt}}(\boldsymbol{x}))} \tag{B.20}
$$

## B.5. Strict boundedness and asymptotic completeness

(1) Strict boundedness: Since $p_{\text{st}}(\boldsymbol{x}) \in (0, 1)$ and $\exp(\delta_{\text{lt}}(\boldsymbol{x})) > 0$ for any finite $\delta_{\text{lt}}(\boldsymbol{x}) \in \mathbb{R}$, we have $0 < p_{\text{st}}(\boldsymbol{x}) \cdot \exp(\delta_{\text{lt}}(\boldsymbol{x})) < 1 + p_{\text{st}}(\boldsymbol{x}) \cdot \exp(\delta_{\text{lt}}(\boldsymbol{x}))$, so:

$$
0 < h_2(\boldsymbol{x}) < 1, \forall \boldsymbol{x} \in X \tag{B.21}
$$

(2) Asymptotic completeness:

(a) Zero-increment lower limit: As $\delta_{\text{lt}}(\boldsymbol{x}) \to -\infty$, $\exp(\delta_{\text{lt}}(\boldsymbol{x})) \to 0$, giving:

$$
\lim_{\delta_{\text{lt}} \to -\infty} h_2(\boldsymbol{x}) = 0 \tag{B.22}
$$

which implies $p_{\text{lt}}(\boldsymbol{x}) \to p_{\text{st}}(\boldsymbol{x})$. In standard single-precision floating-point arithmetic (PyTorch/JAX), when $\delta_{\text{lt}} < -16$, softplus($\delta_{\text{lt}}$) naturally underflows to 0, realizing exact non-strict equality $p_{\text{lt}} = p_{\text{st}}$ without explicit thresholding.

(b) Deterministic default upper limit: As $\delta_{lt}(\boldsymbol{x}) \to +\infty$, dividing numerator and denominator of Eq. (B.20) by $\exp(\delta_{\text{lt}}(\boldsymbol{x}))$ yields:

$$
\lim_{\delta_{\text{lt}} \to +\infty} h_2(\boldsymbol{x}) = \lim_{\delta_{\text{lt}} \to +\infty} \frac{p_{\text{st}}(\boldsymbol{x})}{\exp\left(-\delta_{\text{lt}}(\boldsymbol{x})\right) + p_{\text{st}}(\boldsymbol{x})} = 1 \tag{B.23}
$$

which implies $p_{\text{lt}}(x) \to 1.0$. This completes the proof of Theorem 2.